\documentclass[acmsmall,nonacm]{acmart}
\setcopyright{none}

\usepackage{tikz}
\usepackage{flafter}

\newsavebox{\hostfigurebox}
\newenvironment{hostdiagram}
  {\begin{lrbox}{\hostfigurebox}}
  {\end{lrbox}%
   \ifdim\wd\hostfigurebox>\linewidth
     \resizebox{\linewidth}{!}{\usebox{\hostfigurebox}}%
   \else
     \usebox{\hostfigurebox}%
   \fi}

\newcommand{\bit}{\mathbb B}
\newcommand{\zero}{\mathbf 0}
\newcommand{\remn}[2]{[#1]_{#2}}
\newcommand{\sw}{\mathbf s}
\newcommand{\lw}{\mathbf l}
\newcommand{\yw}{\mathbf y}
\newcommand{\rw}{\mathbf a}
\newcommand{\E}{\mathsf E}
\newcommand{\ind}{\mathbf 1}
\newcommand{\code}{\Gamma}
\newcommand{\Z}{\mathbb Z}
\newcommand{\sset}{V_{\mathrm S}}
\newcommand{\lset}{V_{\mathrm L}}
\newcommand{\bset}{V_{\mathrm B}}
\newcommand{\Id}{\mathcal I}
\newcommand{\pop}{\operatorname{pop}}
\newcommand{\wt}{\operatorname{wt}}
\newcommand{\deficit}{\operatorname{def}_3}
\newcommand{\Clk}{\mathsf{Clock}_m}
\newcommand{\Ld}{\Lambda_{\mathrm{dat}}}
\newcommand{\Lc}{\Lambda_{\mathrm{ctl}}}
\newcommand{\aP}{a_\Phi}
\newcommand{\mk}{\mathsf M}

\begin{document}
\raggedbottom
\theoremstyle{acmdefinition}
\newtheorem{remark}[theorem]{Remark}
\theoremstyle{acmplain}

\title[The Space Complexity of Exact Universality]
{The Space Complexity of Exact Universality in Boolean Networks}

\author{Roberto Casadei}
\affiliation{%
  \department{Department of Computer Science and Engineering}
  \institution{University of Bologna}
  \city{Cesena}
  \country{Italy}
}
\email{roby.casadei@unibo.it}

\author{Niccolò Castronuovo}
\affiliation{%
  \department{Department of Computer Science and Engineering}
  \institution{University of Bologna}
  \city{Cesena}
  \country{Italy}
}
\email{niccolo.castronuovo2@unibo.it}

\author{Alberto Dennunzio}
\affiliation{%
  \department{Department of Informatics, Systems and Communication}
  \institution{University of Milano-Bicocca}
  \city{Milan}
  \country{Italy}
}

\author{Luciano Margara}
\affiliation{%
  \department{Department of Computer Science and Engineering}
  \institution{University of Bologna}
  \city{Cesena}
  \country{Italy}
}
\email{luciano.margara@unibo.it}

\renewcommand{\shortauthors}{Casadei, Castronuovo, Dennunzio, and Margara}

\begin{abstract}
We determine how many Boolean variables a single network
$F:\{0,1\}^n\to\{0,1\}^n$ needs to simulate every
deterministic dynamical system with at most $m$ states,
when distinct states must be encoded by distinct
configurations, each transition must be realized by
exactly one application of $F$, and the network is fixed
independently of the simulated system.

Write $b=\log_2 m$.
Without restrictions on $F$, the minimum is
$\tfrac12 b^2-b\log_2 b+O(b)$.
Our matching explicit encodings support the computation
of arbitrary iterates and first meeting times of trajectories
in $O(b)$ operations on a word RAM with $\Theta(b)$-bit
words and division, provided that the iteration index
fits in a word.

If each coordinate function depends on at most one
variable, we determine the minimum exactly and show
that it is asymptotic to $m^2/(2\ln m)$.
If each coordinate function depends on at most two
variables, the minimum drops to $(\tfrac12+o(1))b^2$,
even when each variable is essential to at most two
coordinate functions.

For simple connected cubic graphs in which every vertex
applies the Exactly-One rule, we prove that the minimum
number of vertices is $\Theta(b^2)$: for all sufficiently
large $m$ it lies between $0.506\,b^2$ and
$(20/3+o(1))\,b^2$.
The lower bound, obtained through an entropy argument
on iterated images, establishes a strict separation
from the unrestricted optimum in the leading
asymptotic constant.
Moreover, for $m\ge5$, no connected graph of maximum
degree at most two achieves universality under this rule.

A universal cubic graph can be constructed
deterministically in $\operatorname{polylog} m$ time,
and an embedding of a target system given by its
transition table can be computed in
$O(m\operatorname{polylog} m)$ bit operations.
\end{abstract}

\ccsdesc[500]{Theory of computation~Models of computation}
\ccsdesc[500]{Theory of computation~Circuit complexity}
\ccsdesc[300]{Theory of computation~Data structures design and analysis}
\ccsdesc[300]{Mathematics of computing~Graph theory}

\keywords{exact universality, space complexity, Boolean networks,
locality, universal trees, labeling schemes, cubic graphs}
\maketitle


\section{Introduction}\label{sec:statement}

A deterministic dynamical system on $m$ states can be encoded
using $\lceil\log_2 m\rceil$ Boolean variables: each state is
assigned a distinct binary configuration, and the transition
function determines how these configurations evolve.
In general, however, the Boolean update function depends on
the particular dynamical system being represented.
In this paper, we investigate how much space is required when
the Boolean update function must be fixed independently of
the system to be simulated. More precisely, we ask whether
a single Boolean network can simulate every deterministic
dynamical system with at most $m$ states, and how the minimum
number of variables required for such universality depends
on the restrictions imposed on the network.
Beyond the existence of universal systems, a fundamental
question is how much additional space universality requires
and how this cost depends on the structure of the underlying
computational model.
In Boolean networks, this question provides a quantitative
way to investigate the relationship between the complexity
of local interactions and the diversity of the global
dynamics they can generate.
Requiring the simulation to preserve individual time steps
further distinguishes this problem from computational
universality alone: the objective is not merely to reproduce
the outcome of a computation, but to reproduce the dynamics
itself, including its transient and periodic behavior.

Throughout the paper, we write $\bit=\{0,1\}$,
$\log=\log_2$, and $b=\log m$.
A Boolean network with $n$ variables is specified by a map
$F:\bit^n\to\bit^n$, whose coordinate functions simultaneously
update the values of all variables at each discrete time step.
We seek a single map $F$ such that, for every finite dynamical
system specified by a map $T:X\to X$ with $1\le |X|\le m$,
there exists an injective map $\varphi:X\to\bit^n$ satisfying
\begin{equation}\label{eq:exact-embedding}
                   F\circ\varphi=\varphi\circ T .
\end{equation}
We call such a map $\varphi$ an \emph{exact embedding} of
the target system into the Boolean network, and we call $F$
an \emph{$m$-universal host}.
The host $F$ is fixed independently of the target system;
only the embedding may depend on it.
Equation~\eqref{eq:exact-embedding} ensures that each transition
of the target system is realized by a single application of
$F$. Together with the injectivity of $\varphi$, this guarantees
that transient lengths, least periods, and the times at which
trajectories merge are preserved.
The images of embeddings of different target systems are
not required to be disjoint.
We measure the space complexity of a host by its number $n$
of Boolean variables, that is, by the number of bits required
to represent one configuration of the network.
We first consider networks with arbitrary update functions,
then restrict the number of variables on which each coordinate
function may depend, and finally require that all variables
obey the same local update rule on an undirected graph.

\paragraph{The space complexity of unrestricted universality}

Let $n_{\rm bin}(m)$ denote the minimum number of variables
of an $m$-universal host when no restrictions are imposed
on its coordinate functions.
A fundamental lower bound follows from the observation that
finite dynamical systems include rooted trees in which every
nonroot vertex is mapped to its parent and the root is fixed.
An $m$-universal host must therefore contain exact embeddings
of all such trees with at most $m$ vertices.
Classical results on universal trees~\cite{GL1968,CCG}
provide the basis for determining the first two terms
of the asymptotic space complexity.

\begin{theorem}[Intrinsic space complexity]\label{th:intrinsic}
The minimum size of an unrestricted common host is
\[
             n_{\rm bin}(m)=\tfrac12 b^2-b\log b+O(b).
\]
\end{theorem}

Thus, although the states of an individual dynamical system
can be encoded using $O(\log m)$ bits, a single Boolean network
capable of simulating all systems of order at most $m$
requires $\Theta((\log m)^2)$ variables.
Our upper bound is constructive and provides explicit state
encodings for arbitrary finite dynamical systems.
Given the encoding of a state and a nonnegative integer $t$,
one can compute the encoding of the state reached after
$t$ transitions.
Given the encodings of two states of the same target system,
one can determine whether their trajectories ever reach the
same state at the same time and, if so, compute the first
such time.
Both queries require $O(b)$ word operations on a RAM with
$\Theta(b)$-bit words and word division, provided that the
iteration index for the first query fits in a word
(Theorem~\ref{th:jump}).

\paragraph{The effect of locality on space complexity}

We next investigate how the space complexity of universality
changes when the coordinate functions of the Boolean network
are restricted to depend on a small number of variables.
For a positive integer $r$, let $L_r(m)$ denote the minimum
number of variables of an $m$-universal host in which each
coordinate function depends on at most $r$ variables.
The coordinate functions need not be identical, and the sets
of variables on which they depend may differ.
A coordinate function may also depend on the variable whose
value it updates.
We establish a sharp asymptotic separation between the two
smallest positive values of $r$:
\[
        L_1(m)\sim\frac{m^2}{2\ln m},
        \qquad
        L_2(m)\sim\frac12 b^2.
\]

For $r=1$, we determine the minimum number of variables
exactly, identifying separately the space requirements
associated with transient and periodic dynamics
(Theorem~\ref{th:unary}).
For $r=2$, we show that the leading asymptotic term of the
unrestricted space complexity can be recovered, even under
the additional restriction that each variable is an essential
variable of at most two coordinate functions
(Theorem~\ref{th:binary}).
Consequently, increasing the maximum number of essential
variables of each coordinate function from one to two
reduces the space complexity of universality from nearly
quadratic in $m$ to quadratic in $\log m$.

We also establish a necessary structural property of
asymptotically optimal hosts with locality at most two and
bounded fan-out: all but $o(b^2)$ of their coordinate
functions must be affine over $\mathbb F_2$
(Proposition~\ref{prop:sparsity}).

\paragraph{Universality with a common local rule on cubic graphs}

The preceding models allow different coordinate functions
to depend on different sets of variables, without requiring
the dependency relation to be symmetric.
We now consider Boolean networks whose interactions are
described by an undirected graph and whose vertices all
apply the same local update rule.
Let $G$ be a finite simple undirected graph, and let $N_G(v)$
denote the open neighborhood of a vertex $v$.
Each vertex holds a Boolean state, and all vertices update
their states simultaneously.
We focus on the Exactly-One rule $\E$, defined on Boolean
inputs of any finite arity, which returns one if and only if
exactly one of its arguments is one.
The global update function $F_G$ induced by this rule is
defined by
\begin{equation}\label{eq:local}
     (F_G(x))_v=\E\bigl((x_u)_{u\in N_G(v)}\bigr)
               =\ind\left\{\sum_{u\in N_G(v)}x_u=1\right\}.
\end{equation}
In particular, if $G$ is cubic, every vertex applies the
same symmetric ternary Boolean function to the current
states of its three neighbors.

Let $n_{\E}(m)$ denote the minimum number of vertices of
a simple connected cubic graph whose Exactly-One update
function is $m$-universal.
Throughout the paper, a minimum is understood to be
$+\infty$ if the corresponding class is empty.

\begin{theorem}[Exact universality on cubic graphs]\label{th:main}
For every $m\ge2$ there is a simple connected cubic graph $G_m$
whose Exactly-One map embeds every finite dynamical system of order
at most $m$. Moreover,
\[
  0.506<
  \liminf_{m\to\infty}\frac{n_\E(m)}{b^2}
  \le \limsup_{m\to\infty}\frac{n_\E(m)}{b^2}
  \le \frac{20}{3}.
\]
\end{theorem}

This result shows that exact universality can be achieved
with $\Theta((\log m)^2)$ vertices even under the structural
restrictions of Theorem~\ref{th:main}.
The order of growth is therefore the same as in the
unrestricted case, but these restrictions impose a strictly
positive additional cost at the quadratic scale.
The existence of a limit for $n_\E(m)/b^2$ remains open.
The lower bound is obtained through an entropy argument
that estimates the amount of information retained by
successive iterates of the global update function.
This technique also provides a way to investigate the
space requirements of other local update rules.
Moreover, degree three is minimal for universality under
Exactly-One on connected graphs: no connected graph of
maximum degree at most two can embed even the identity
map on five states (Proposition~\ref{prop:degree}).
Our construction also provides algorithmic guarantees,
both for constructing the universal graph and for computing
an embedding of a given target system into it.

\begin{theorem}[Uniformity and efficient embedding]\label{th:algorithm}
The graph $G_m$ can be constructed deterministically in
$\mathrm{polylog}\,m$ time.
Given the successor table of a target of order at most $m$,
an explicit embedding into $G_m$ can be computed in
$O(m\,\mathrm{polylog}\,m)$ bit operations.
\end{theorem}

It is important to distinguish the space required to
represent one configuration of the host from the space
required to store an embedding explicitly.
Although each configuration of the constructed host requires
only $O((\log m)^2)$ bits, a table containing the encodings
of all states of a target system may be considerably larger.
We also investigate what happens when the requirement that
the host be independent of the target system is removed.
Even if the interaction graph may depend on the target,
there exist $m$-state systems for which every simple
connected cubic Exactly-One graph admitting an exact
embedding requires $\Omega(b^2/\log b)$ vertices.
We establish the same lower bound for target-dependent
Boolean circuits under a size convention that accounts
for the number of state variables
(Section~\ref{sec:algorithms}).


\paragraph{Broader significance}
Three aspects of our results are relevant beyond Boolean
networks.
First, exact universality is equivalent to the existence of
successor labeling schemes for functional graphs with
injective labels and a common decoder
(Section~\ref{ssec:successor}).
Theorem~\ref{th:jump} provides such a scheme whose label
length is optimal up to an additive $O(b)$ term, capturing
both the leading and the second-order term, while supporting
efficient computation of arbitrary iterates and first
meeting times of trajectories.
Second, the lower bounds of Section~\ref{sec:price} rely
on a general principle: a universal host must keep many
states distinguishable after any fixed number of iterations
(Lemma~\ref{lem:long-image}), whereas regular input coverage
combined with a biased common local rule imposes
information-theoretic constraints on the cardinality of
iterated images.
This approach extends to unbalanced common rules of
arbitrary arity with regular input coverage and does not
require symmetry of the interaction graph
(Remark~\ref{rem:regular}).
Third, our constructions address the distinction between
evaluating Boolean functions and reproducing dynamical
systems step by step.
In particular, the clock of Section~\ref{sec:fast}, whose two
lap durations differ by exactly one physical update, is a
key ingredient in reconciling internal computational delays
with exact time preservation and realizing every least
period up to $m$.

\paragraph{Relation to previous work}

The problem of reproducing the dynamics of one system
within another arises naturally in the study of cellular
automata, Boolean networks, and dynamical systems on
graphs~\cite{VonNeumann1966,Kauffman1969,MortveitReidys2008}.
Several notions of simulation have been introduced in
these settings.
Intrinsic simulation often requires the encoding to have
a prescribed block structure and allows a transition of
the simulated system to correspond to several transitions
of the simulating system
\cite{Ollinger2008,Ollinger2009,RiosWilsonTheyssier2024I}.
Other simulation models rely on prescribed update schedules
\cite{BridouxCastilloRamirezGadouleau2020,BridouxGadouleauTheyssier2020}.
Our setting differs in two respects: the encoding is an
arbitrary injection, rather than a map required to satisfy
a prescribed spatial structure, and the update is synchronous
and preserves individual time steps, as expressed by
\eqref{eq:exact-embedding}.

Related questions arise in the study of interaction graphs
of isomorphic automata networks
\cite{BridouxEtAl2023,BridouxPicardMarchettoRichard2026,aracena2026},
where the objective is to determine which interaction
graphs can realize a prescribed dynamics up to isomorphism.
In contrast, we require each target system to be realized
on a forward-invariant subset of the configuration space
of a common host, and seek to determine the minimum space
required for such universality.

The computational capabilities of Exactly-One networks
have been investigated by Goles, Adamatzky, Montealegre,
and R{\'i}os-Wilson~\cite{GAMRW2021}, who show that networks
of bounded degree governed by this rule can evaluate
arbitrary Boolean functions.
Our construction builds on their directional wire.
R{\'i}os-Wilson and Theyssier~\cite{RiosWilsonTheyssier2024II}
develop a general method for composing computational
gadgets on undirected networks.
The ability to evaluate Boolean functions does not,
however, directly establish exact universality in our
sense: a construction in which each simulated transition
requires several physical updates does not necessarily
preserve the least periods of the target system.
We address this difficulty by constructing a programmable
clock with two possible return times that differ by
exactly one physical update.
A companion manuscript~\cite{CDM-classification} investigates
the classification of symmetric ternary Boolean rules
with respect to exact universality on cubic graphs.
The results of the present paper do not depend on it.
In Section~\ref{sec:price}, we apply our lower-bound techniques
to these rules.

Our work is also related to labeling schemes and implicit
graph representations~\cite{KNR1992,AlstrupDK2017}.
An exact embedding into a common host can be interpreted
as a labeling scheme in which a fixed function computes
the label of the successor of a state.
Freedman et al.~
\cite[Sections~3.5--3.6 of the full version]{FreedmanEtAl2017}
relate parent labeling schemes to universal trees and
provide level-ancestor labels of length
$\frac12 b^2+O(b)$ for rooted trees.
Our lower bound in Theorem~\ref{th:intrinsic} follows their
parent-labeling argument (Proposition~\ref{prop:state-count}), and its
extension to iterated images (Lemma~\ref{lem:long-image}) is used in
Section~\ref{sec:price}.
Unlike their level-ancestor labels, our labels also attain the
second term $-b\log b$.
Our labeling scheme extends the setting from rooted trees
to arbitrary finite dynamical systems, at an additional cost of
$O(b)$ bits, and represents transient and periodic dynamics within
a common encoding.
It also supports direct computation of arbitrary iterates
and synchronous meeting times without traversing the
intermediate states of the corresponding trajectories.
The underlying weighted path code (Lemma~\ref{lem:path-code})
decomposes the encoding into independent countdowns, and all our
constructions with restricted locality rest on this decomposition.

Table~\ref{tab:summary} summarizes our quantitative
results, distinguishing universal hosts from
target-dependent hosts.

\begin{table}[!htbp]
\caption{Summary of space complexity bounds, measured by
the number of Boolean variables, the number of vertices,
or circuit size (including the state variables), depending
on the model.
Here $b=\log_2 m$,
$g(b)=\Theta(\log b\log\log b)$ as $b\to\infty$, and
$S_m$, $P_m$ are as defined in Section~\ref{ssec:locality}.
All logarithms are to base two unless otherwise indicated.
All asymptotic bounds are understood as $m\to\infty$, and
the lower bound $0.506\,b^2$ holds for all sufficiently
large $m$.
Merged cells indicate a characterization of the minimum
or an impossibility result.
For target-dependent models, the bounds refer to the
worst case over systems of order $m$.}
\label{tab:summary}
\centering
\small
\renewcommand{\arraystretch}{1.15}
\begin{tabular}{@{}lccl@{}}
\toprule
Model & Lower bound & Upper bound & Reference\\
\midrule
\multicolumn{4}{@{}l}{\textit{Universal hosts}}\\
\addlinespace[2pt]
Unrestricted
 & \multicolumn{2}{c}{$\tfrac12 b^2-b\log b+O(b)$}
 & Thm.~\ref{th:intrinsic}\\
Locality $1$
 & \multicolumn{2}{c}{$S_m+P_m\sim m^2/(2\ln m)$}
 & Thm.~\ref{th:unary}\\
Locality $2$, fan-out $\le2$
 & $\tfrac12 b^2-b\log b-O(b)$
 & $\tfrac12 b^2+O(b\,g(b))$
 & Thm.~\ref{th:binary}\\
Connected cubic, Exactly-One
 & $0.506\,b^2$
 & $\tfrac{20}{3}b^2+O(b\,g(b))$
 & Thm.~\ref{th:main}\\
Connected, max.\ degree $\le2$, Exactly-One
 & \multicolumn{2}{c}{Impossible for $m\ge5$}
 & Prop.~\ref{prop:degree}\\
\midrule
\multicolumn{4}{@{}l}{\textit{Target-dependent hosts}}\\
\addlinespace[2pt]
Connected cubic, Exactly-One
 & $\Omega(b^2/\log b)$
 & $O(b^2)$
 & Thm.~\ref{th:individual}\\
Boolean circuit
 & $\Omega(b^2/\log b)$
 & $\tfrac12 b^2+O(b\,g(b))$
 & Thm.~\ref{th:dc}\\
\bottomrule
\end{tabular}
\end{table}

\paragraph{Organization of the paper}

Sections~\ref{sec:preliminaries} and~\ref{sec:product}
establish the unrestricted space complexity bound and
introduce a weighted path encoding for finite dynamical
systems.
Sections~\ref{ssec:locality} and~\ref{sec:logic}
investigate the effect of locality on space complexity,
determining the exact minimum for locality one and
the optimal leading asymptotic term for locality two.
Sections~\ref{sec:gadget}--\ref{sec:finish}
develop the construction of universal cubic graphs
governed by the Exactly-One rule.
The construction combines compact representations of
transient dynamics with programmable clocks that realize
prescribed least periods in physical time.
Section~\ref{sec:price} establishes lower bounds on the
space complexity of structurally restricted hosts by
analyzing the information retained by iterated images
of their global update functions.
Finally, Section~\ref{sec:algorithms} investigates
the space complexity of target-dependent hosts
and Boolean circuits.


\section{Universal hosts and their iterated images}\label{sec:preliminaries}

A finite dynamical system $(X,T)$ consists of a nonempty finite set $X$
and a map $T:X\to X$. Its order is $|X|$. Powers of a map denote iterates,
with $T^0=\mathrm{id}_X$. A state is periodic if some positive iterate
fixes it. The smallest such exponent is its \emph{least period}.
The \emph{transient length} of a state is its distance to the first
periodic state on its trajectory. Each weak component of the functional
graph of $T$ consists of a directed cycle with rooted trees directed
towards its vertices~\cite[Section II.5.2]{FS2009}. A fixed point counts
as a cycle of length one.

\begin{definition}[Exact embedding and universality]\label{def:embedding}
An exact embedding of $(X,T)$ into $(Y,U)$ is an injection
$\varphi:X\to Y$ satisfying $U\circ\varphi=\varphi\circ T$.
The host $(Y,U)$ is $m$-universal if such an embedding exists
for every system $(X,T)$ with $1\le |X|\le m$.
\end{definition}

The equation implies $U^t\circ\varphi=\varphi\circ T^t$ for
every integer $t\ge0$. Injectivity gives, for any $x,y\in X$ and
integers $s,t\ge0$,
\[
 U^s(\varphi(x))=U^t(\varphi(y))
 \quad\Longleftrightarrow\quad T^s(x)=T^t(y).
\]
Thus transient lengths, least eventual periods, and all coalescences
are preserved. The image of an embedding is forward-invariant and
the restriction of $U$ to that image is conjugate to $T$.
Embeddings compose. The adjective \emph{common} emphasizes that the
host is fixed independently of the target.

The synchronous product updates every factor at once. Exact embeddings
are preserved by products. A disjoint union of interaction graphs
realizes the product of their configuration dynamics. We also use the
disjoint union of \emph{state spaces}, with each update acting within
its own summand. In this case the numbers of states add.

\paragraph{Notation}\label{sec:size-parameters}
Fix $m\ge2$ and $k=\lceil b\rceil=\lceil\log m\rceil$. Write
$[n]=\{1,\ldots,n\}$, $[n]_0=\{0,\ldots,n\}$, and $\remn{a}{\ell}$
for the least nonnegative residue of $a$ modulo $\ell\ge1$.
Let $(z)_+=\max\{z,0\}$, let $\pop(N)$ count the ones in the binary
expansion of $N\ge0$, and let $\zero$ denote an all-zero word.
We use $\ln$ for the natural logarithm.

\subsection{A lower bound from universal trees}\label{sec:benchmark}
Let $u(m)$ be the minimum order of an undirected tree containing every
$m$-vertex tree as a subgraph. Chung, Coppersmith, and Graham~\cite[Eq.~(1)]{CCG},
building on Gol'dberg and Livshits~\cite{GL1968}, give
\begin{equation}\label{eq:ccg}
             \log u(m)=\tfrac12 b^2-b\log b+O(b).
\end{equation}
Only the lower bound implicit in~\eqref{eq:ccg} is used in this paper.
All our upper bounds are proved by explicit constructions.
We adapt the parent-labeling argument of Freedman et al.~\cite[Lemma~3.6 of the full version]{FreedmanEtAl2017} to a family
of hosts and then to the successive images of one host.

\begin{proposition}[State count]\label{prop:state-count}\label{prop:lower}
Let $(Y_i,U_i)$ be a finite family of finite systems. If every rooted
tree on $m$ vertices, with the root fixed and every other vertex
mapped to its parent, embeds in some member, then
$\sum_i |Y_i|\ge u(m)$. In particular $n_{\rm bin}(m)\ge\log u(m)$.
\end{proposition}

\begin{proof}
Form the disjoint union of the state spaces with their respective
updates. The resulting host has $\sum_i |Y_i|$ states. For each fixed point,
join every other state in its basin to its successor. Each basin gives
a tree rooted at the fixed point. Discard the states whose trajectories
reach no fixed point. They cannot contain an embedded tree, since its
root is mapped to a fixed point and every embedded vertex reaches it.
Join the roots in a path to form
one tree without adding vertices. Orient any $m$-vertex tree towards
a root and fix the root. Its embedded copy lies in one of these basins,
so the resulting tree has at least $u(m)$ vertices.
\end{proof}

The same obstruction persists after any fixed number of updates.
This fact will let us use a bound on image size even if most initial
configurations disappear immediately.

\begin{lemma}[Long images]\label{lem:long-image}
Let $(Y,U)$ be a finite $m$-universal system and let $1\le \tau<m$ be an integer. Then
$|U^\tau(Y)|\ge u(\lfloor m/(\tau+1)\rfloor)$.
\end{lemma}

\begin{proof}
Put $m'=\lfloor m/(\tau+1)\rfloor\ge1$ and let $S$ be a tree on $m'$
vertices, rooted at $\rho$ with parent map $\pi$. Attach to every vertex
$v$ a new directed path of $\tau$ vertices ending at $v$, and let $T_S$ map
each vertex to its parent, with $T_S(\rho)=\rho$. The resulting system has
$(\tau+1)m'\le m$ states, so it embeds by some $\varphi$. Every
$v\in V(S)$ is $T_S^\tau$ of the first vertex of its path, so
$\varphi(v)\in U^\tau(Y)$ and $\varphi(\rho)$ is a fixed point.

The image $I=U^\tau(Y)$ is forward invariant. Apply the fixed-point
basin construction of Proposition~\ref{prop:state-count} to $U|_I$.
The resulting tree contains the embedded copy of every such $S$
because $\varphi(\rho)$ is fixed and every $\varphi(v)$ reaches it
inside $I$. Thus $|I|\ge u(m')$.
\end{proof}

For fixed $\tau$, \eqref{eq:ccg} gives
$\log u(\lfloor m/(\tau+1)\rfloor)\ge\frac12b^2-b\log b-O_\tau(b)$.

\section{Encoding a functional graph}\label{sec:product}\label{sec:labels}

\subsection{Successor labels}\label{ssec:successor}

\begin{definition}[Successor labeling scheme]\label{def:successor-labeling}
Let $n\ge1$ and let $D:\bit^n\to\bit^n$ be a map, called the
\emph{decoder}. An \emph{$n$-bit successor labeling scheme with decoder
$D$} for systems of order at most $m$ assigns to every system $(X,T)$
with $1\le|X|\le m$ an injection $\lambda_T:X\to\bit^n$ such that
$\lambda_T(T(x))=D(\lambda_T(x))$ for every $x\in X$.
\end{definition}

Thus a decoder works for all targets precisely when it is an
$m$-universal host. The labels of any one target form a forward-invariant
set. In a rooted tree with fixed root, the root is the unique vertex
whose label is fixed by the decoder.

\subsection{A weighted path code}\label{ssec:path-code}
We use three kinds of factors. A fixed bit $\Id$ keeps its value.
A countdown $\mathcal D^{(M)}$ sends $i\in[M]_0$ to $(i-1)_+$.
The clock $\Clk$ sends $(\ell,a)$ to $(\ell,\remn{a+1}{\ell})$
for $1\le\ell\le m$ and $a\in[\ell-1]_0$.
Its state space consists of one cycle of each possible length.

For a state in a tree, record each branching decision together with
the time at which it becomes irrelevant. A decision needs to survive
only until the trajectory reaches the corresponding parent. We will
charge a higher weight to bits in higher positions, so that their
maximum lifetimes decrease geometrically.

\begin{lemma}[Weighted path code]\label{lem:path-code}\label{lem:product}
For $0\le j<k$ put $M_j=\lfloor(m-1)/2^j\rfloor$. Every system $(X,T)$ with
$1\le|X|\le m$ has an exact embedding $\psi_T$ into
\[
  \mathcal W_m=\Id^k\times\mathcal D^{(m-1)}\times
  \prod_{j=0}^{k-1}\mathcal D^{(M_j)}\times\Clk .
\]
Moreover, if $d$ is the value of the factor $\mathcal D^{(m-1)}$ and
$u_j$ that of $\mathcal D^{(M_j)}$ in $\psi_T(x)$, then
\begin{equation}\label{eq:weight}
  d+\sum_{j=0}^{k-1}2^ju_j\le m-1 .
\end{equation}
\end{lemma}

\begin{proof}
\emph{Setup.} Let $C$ be a weak component of the functional graph of $T$,
with cycle $c_0,\ldots,c_{\ell-1}$ and $T(c_i)=c_{[i+1]_\ell}$. Removing the
cycle arcs leaves a tree rooted at each cycle vertex, with arcs directed
towards the root. Order the children of every vertex by nonincreasing
subtree size, breaking ties once and for all. For $x\in C$ let $d=d(x)$
be its distance to the cycle and $p=p(x)$ the index with $T^d(x)=c_p$. Let
$v_0=c_p,v_1,\ldots,v_d=x$ be the root-to-state path, $r_i\ge1$ the rank of
$v_i$ among the children of $v_{i-1}$, and $s_i$ the order of the subtree
rooted at $v_i$. Put $P_0=1$ and $P_i=\prod_{h=1}^ir_h$.

\emph{Subtree sizes.} The subtree of $v_{i-1}$
contains $v_{i-1}$ and the subtrees of its first $r_i$ children, each of
order at least $s_i$. Thus $s_{i-1}\ge1+r_is_i$. By induction on $l$,
$s_0\ge\sum_{i=0}^{l-1}P_i+P_ls_l$ for $0\le l\le d$.
Taking $l=d$ gives $\sum_{i=0}^dP_i\le s_0\le m$ since $s_d\ge1$.

\emph{Selecting positions.} Number positions and binary digits from zero, starting at the least significant bit.
Given $S_1,\ldots,S_{i-1}$, let
$f_i(0)<f_i(1)<\cdots$ enumerate $\mathbb Z_{\ge0}\setminus(S_1\cup\cdots\cup
S_{i-1})$, and let
\[
  S_i=\{f_i(h): \text{bit $h$ of $r_i-1$ equals one}\}.
\]
Set $u_j=d-i+1$ if $j\in S_i$, and $u_j=0$ if $j\notin S_1\cup\cdots\cup
S_d$. Let $a_i=|S_1|+\cdots+|S_{i-1}|$. Since $N\ge2^{\pop(N)}-1$ for every
$N\ge0$, we have $|S_l|=\pop(r_l-1)\le\log r_l$ and hence
$a_i\le\log P_{i-1}$. Among the $a_i+h+1$ integers $0,\ldots,a_i+h$ at
most $a_i$ are not free, so $f_i(h)\le a_i+h$. Therefore
\[
  W_i=\sum_{j\in S_i}2^j\le2^{a_i}(r_i-1)\le P_{i-1}(r_i-1)=P_i-P_{i-1},
\]
and, exchanging the order of summation,
\[
  \sum_j2^ju_j=\sum_{i=1}^d(d-i+1)W_i
  \le\sum_{i=1}^d(d-i+1)(P_i-P_{i-1})=\sum_{l=1}^d(P_l-1).
\]
The subtree bound now gives
$d+\sum_j2^ju_j\le\sum_{l=1}^dP_l\le s_0-1\le m-1$, which
is~\eqref{eq:weight}. In particular $u_j\le M_j$ for $j<k$, and
$u_j=0$ for $j\ge k$ because $2^k\ge m$. Also $d\le m-1$.

\emph{The code.} Give the at most $m\le2^k$ components distinct
identifiers $\chi_C\in\bit^k$ and put
\[
  \psi_T(x)=\bigl(\chi_C,\ d,\ (u_j)_{0\le j<k},\ (\ell,[p-d]_\ell)\bigr).
\]
\emph{Injectivity.} The identifier gives $C$. The clock state and $d$ give
$p$ and hence $v_0$. For $i=1,\ldots,d$ we have
$S_i=\{j:u_j=d-i+1\}$, since the values $d-i+1$ are distinct and positive.
Knowing $S_1,\ldots,S_{i-1}$ we know $f_i$, and the indices $h$ with
$f_i(h)\in S_i$ are the one-bits of $r_i-1$. This recovers $r_i$, hence
$v_i$, and finally $x$.

\emph{Commutation.} If $d\ge1$, then $T(x)=v_{d-1}$ has the same ranks
$r_1,\ldots,r_{d-1}$, the same sets $S_1,\ldots,S_{d-1}$ and depth $d-1$.
Its branch values are $(u_j-1)_+$. Positions of $S_i$ with $i<d$
take the value $(d-1)-i+1=u_j-1$, and positions of $S_d$, which had value
one, become free. The depth decreases by one and the phase
increases by one modulo $\ell$. If $d=0$ then $x=c_p$, all branch values are zero and
remain zero, and $p$ advances by one. The identifier never changes. Thus
the product map sends $\psi_T(x)$ to $\psi_T(T(x))$.
\end{proof}

\begin{remark}\label{rem:path-widths}
The integer $m-1$ has exactly $k$ binary digits. Dropping its $j$ least
significant bits gives $M_j$, hence $\lceil\log(M_j+1)\rceil=k-j$.
The branch countdowns therefore use $k(k+1)/2=\frac12b^2+O(b)$ bits
in ordinary binary notation.
\end{remark}

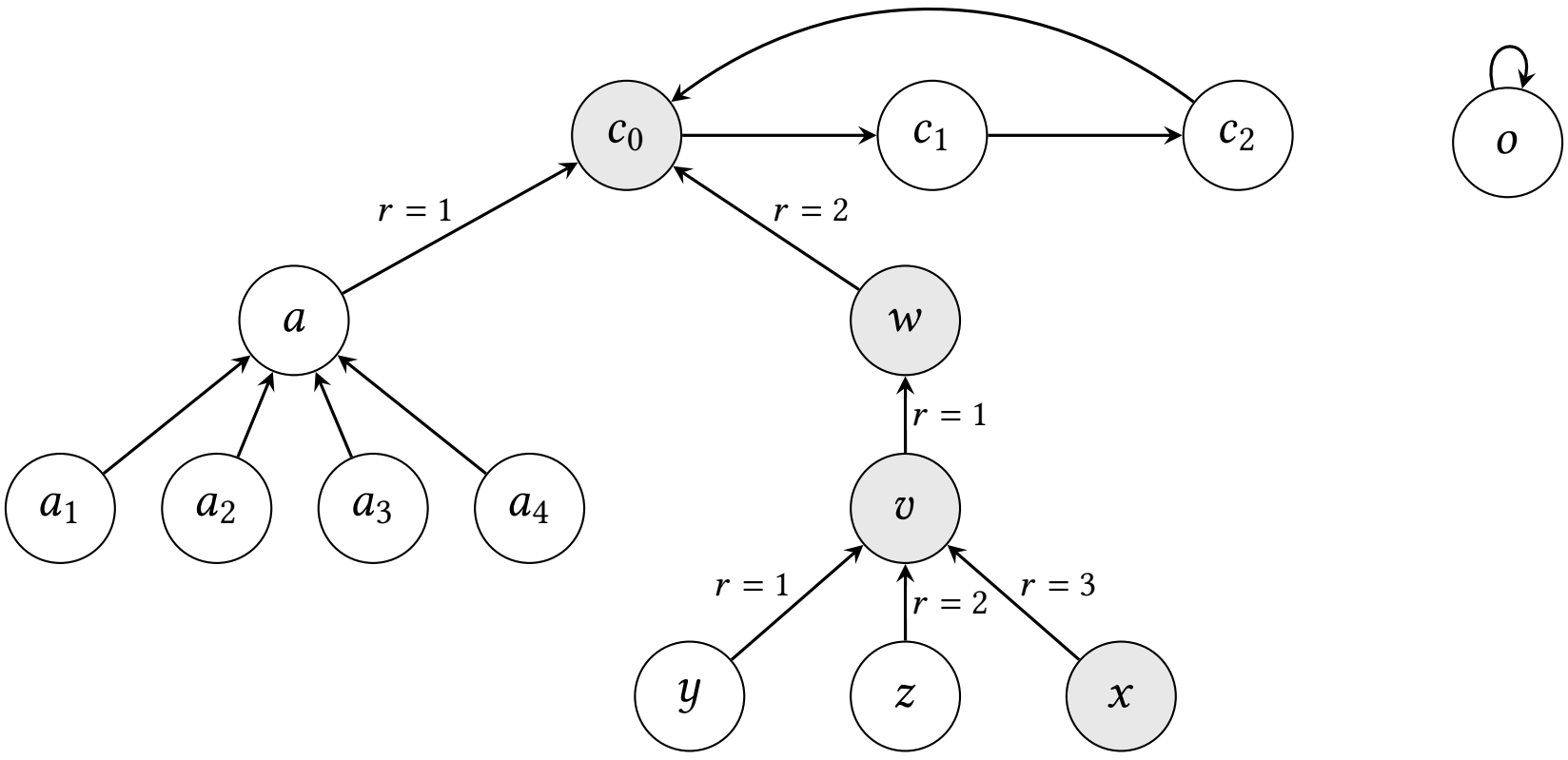
\begin{figure}[!htbp]
\centering
\begin{hostdiagram}
\begin{tikzpicture}[
  x=1.25cm,y=.99cm,>=stealth,
  st/.style={circle,draw,minimum size=7.6mm,inner sep=0pt},
  pathst/.style={st,fill=black!9},
  arr/.style={->,semithick},
  rk/.style={fill=white,inner sep=1pt,font=\scriptsize}
]
\node[pathst] (c0) at (2.1,0) {$c_0$};
\node[st] (c1) at (3.8,0) {$c_1$};
\node[st] (c2) at (5.5,0) {$c_2$};
\draw[arr] (c0)--(c1);
\draw[arr] (c1)--(c2);
\draw[arr] (c2) to[bend right=37] (c0);
\node[st] (w) at (7.0,-0.05) {$o$};
\draw[arr] (w) to[loop above,looseness=5] (w);

\node[st] (u) at (0.25,-1.30) {$a$};
\node[pathst] (b) at (3.65,-1.30) {$w$};
\draw[arr] (u)--node[rk,above left] {$r=1$} (c0);
\draw[arr] (b)--node[rk,above right] {$r=2$} (c0);
\foreach \j/\pos in {1/-1.05,2/-0.18,3/0.69,4/1.56}{
  \node[st] (u\j) at (\pos,-2.62) {$a_{\j}$};
  \draw[arr] (u\j)--(u);
}
\node[pathst] (v) at (3.65,-2.62) {$v$};
\node[st] (y) at (2.45,-3.94) {$y$};
\node[st] (z) at (3.65,-3.94) {$z$};
\node[pathst] (x) at (4.85,-3.94) {$x$};
\draw[arr] (v)--node[rk,right] {$r=1$} (b);
\draw[arr] (y)--node[rk,above left] {$r=1$} (v);
\draw[arr] (z)--node[rk,right] {$r=2$} (v);
\draw[arr] (x)--node[rk,above right] {$r=3$} (v);
\end{tikzpicture}
\end{hostdiagram}
\caption{A system with 14 states. The arrows give the update.
Read the ranks on the shaded path $(c_0,w,v,x)$ away from the cycle.
The fixed point $o$ is a separate component.}
\label{fig:encoding-example}
\Description{A directed functional graph with a three-cycle and two trees attached at one cycle vertex, and a separate fixed point. The shaded path selects one child of rank two, then a child of rank one, then a child of rank three.}
\end{figure}

\paragraph{An example}
Figure~\ref{fig:encoding-example} has $m=14$, $k=4$, and branch
capacities $(13,6,3,1)$. The two children of $c_0$ have equally large
subtrees. Give $w$ rank two, and rank the children of $v$ as $y,z,x$.
The ranks on the path from $c_0$ to $x$ are $(2,1,3)$.
Rank two uses position zero. Rank one needs no positions. For rank
three the integer $3-1$ has a one in bit one, which selects the
second free position, namely position two. The selected sets are
therefore $\{0\},\varnothing,\{2\}$.

Omitting the common identifier, the states $x,z$ and their common
successor $v$ have the following codes.
\[
\begin{array}{@{}cclc@{}}
 \toprule
 \text{State}&d&(u_0,u_1,u_2,u_3)&(\ell,\text{phase})\\
 \midrule
 x&3&(3,0,1,0)&(3,0)\\
 z&3&(3,1,0,0)&(3,0)\\
 v&2&(2,0,0,0)&(3,1)\\
 \bottomrule
\end{array}
\]
The two differing entries expire together in one step. The first
entry survives for two more steps, until the trajectory reaches $c_0$.

\paragraph{Computing the codes}
Prune the indegree-zero vertices successively, accumulating subtree
sizes at their parents. The remaining cycles determine the components.
Sort the children of each vertex as above and traverse each tree from
its root. To extend a parent's code to a child of rank $r$, increment
each positive $u_j$ and scan the free positions in increasing order,
setting the $h$-th free position (numbered from zero) to bit $h$ of $r-1$. Update the depth and
subtract one from the phase modulo $\ell$. By~\eqref{eq:weight}, the
first $k$ positions suffice. Sorting takes $O(|X|\log m)$ comparisons
and each edge costs $O(k)$ word operations. Thus all codes can be
constructed in $O(m\,\mathrm{polylog}\,m)$ bit operations.

\subsection{Jump labels with the optimal second term}\label{ssec:jump}

\begin{theorem}[Jump labels]\label{th:jump}
For every $m\ge2$ there are injective labelings $\Lambda_T:X\to\bit^{n_m}$
of all systems $(X,T)$ with $1\le|X|\le m$, with $n_m=\frac12b^2-b\log b+O(b)$.
The query algorithms are common to all targets and know $m$.
\begin{enumerate}
\item Given $\Lambda_T(x)$ and an integer $t\ge0$, one can compute
      $\Lambda_T(T^t(x))$.
\item Given $\Lambda_T(x)$ and $\Lambda_T(y)$, one can compute
      $\mu(x,y)=\min\{t\ge0:T^t(x)=T^t(y)\}$, with $\min\varnothing=+\infty$.
\item On a RAM with $\Theta(b)$-bit words and word division, each query
      takes $O(b)$ word operations, provided that the iteration index
      in query~(1) fits in a word.
\end{enumerate}
The length is optimal up to $O(b)$, already for $t=1$ on rooted trees.
\end{theorem}

\begin{proof}
Use $\psi_T$ from Lemma~\ref{lem:path-code}. Let
$A=\lceil\log(m/k)\rceil$, so $0\le A\le k$, and for $0\le j<k$ let
$w_j=(A-j)_+$. Write $u_j=2^{w_j}h_j+l_j$ with integers $h_j\ge0$ and
$0\le l_j<2^{w_j}$. Start the label with $\chi_C$, $d$, $\ell-1$ and
$[p-d]_\ell$, each in $k$ bits. Append each $l_j$ in $w_j$ bits
(in increasing order of $j$), followed by
$1^{h_0}0\,1^{h_1}0\cdots1^{h_{k-1}}0$ padded with zeros to $2k$ bits.
The first $k$ zero delimiters in this last field determine all the $h_j$.

The string fits because $\sum_jh_j<k$. Indeed $j+w_j\ge A$ for all $j$, so
$2^Ah_j\le2^{j+w_j}h_j\le2^ju_j$. Summing and using~\eqref{eq:weight} gives
$2^A\sum_jh_j\le m-1<m\le k2^A$. The fixed fields $l_j$ use
$\sum_{j<k}(A-j)_+=A(A+1)/2$ bits, and the remaining fields use exactly $6k$ bits.
Since $k=b+O(1)$, we have $A=b-\log b+O(1)$ and
$A(A+1)/2=\frac12b^2-b\log b+O(b)$. The label determines $\psi_T(x)$, so
$\Lambda_T$ is injective.

(1) By Lemma~\ref{lem:path-code},
$\psi_T(T^t(x))$ is obtained by replacing $d$ and every $u_j$ by
$(d-t)_+$ and $(u_j-t)_+$, and the phase $a$ by $[a+t]_\ell$. Decode,
update and re-encode field by field.

(2) Distinct component identifiers imply $\mu(x,y)=+\infty$.
Within a component both phases advance by the same amount modulo the
same $\ell$, so different phases also give $\mu(x,y)=+\infty$.
Otherwise let $z=(d,u_0,\ldots,u_{k-1})$ and $z'$ be the
corresponding vectors of $x$ and $y$. Then
\[
  \mu(x,y)=\max\bigl(\{0\}\cup\{\max(z_i,z'_i):z_i\ne z'_i\}\bigr).
\]
Indeed, after $t$ steps the coordinates are $(z_i-t)_+$ and $(z'_i-t)_+$,
so equal coordinates stay equal and unequal ones first agree when the larger
reaches zero. When all coordinates agree, all fields of $\psi_T$ agree,
and injectivity gives $T^t(x)=T^t(y)$.

(3) Read and write the packed fields in order. Each field occupies
$O(1)$ words, and the unary part takes $O(k)$ bit inspections in total.
Only $\min(t,m)$ and $[t]_\ell$ are needed. This takes $O(k)=O(b)$
word operations, including the output.

For optimality, extend the one-step query arbitrarily on unused
strings. On rooted trees it gives a common parent map with the root
fixed. Proposition~\ref{prop:state-count} and \eqref{eq:ccg} give
$n_m\ge\frac12 b^2-b\log b-O(b)$.
\end{proof}

\begin{proof}[Proof of Theorem~\ref{th:intrinsic}]
The query in Theorem~\ref{th:jump} with $t=1$ supplies the matching
upper bound on all targets. Its extension on unused strings yields a
map on $\bit^{n_m}$. The lower bound is Proposition~\ref{prop:state-count}.
\end{proof}

\section{The cost of one input per output}\label{ssec:locality}

\begin{definition}[Locality]\label{def:locality}
For a decoder $D:\bit^n\to\bit^n$, let $J_i\subseteq[n]$ be the set
of essential input variables of output $i$: an index $j$ belongs to $J_i$
if changing only input $j$ can change output $i$. The decoder has
\emph{locality $r$} if $|J_i|\le r$ for every $i\in[n]$.
Its \emph{fan-out} is
$\max_{j\in[n]}|\{i:j\in J_i\}|$. Let $L_r(m)$ be the least $n$ such that
some decoder on $n$ bits of locality $r$ is $m$-universal.
\end{definition}

The functions and the sets $J_i$ may vary with $i$. Self-dependence is
allowed, and the dependency relation need not be symmetric.
Put
\[
  S_m=\sum_{j\ge0}\Bigl\lfloor\frac{m-1}{2^j}\Bigr\rfloor=2(m-1)-\pop(m-1),
  \qquad
  P_m=\sum_{p\le m\text{ prime}}Q_p,\quad Q_p=p^{\lfloor\log_p m\rfloor},
\]
so that $Q_p$ is the largest power of $p$ not exceeding $m$.

\begin{theorem}[One input per output]\label{th:unary}
\begin{enumerate}
\item For the class of rooted trees with at most $m$ vertices and fixed
      root, the minimum number of bits of a universal affine decoder
      $D(y)=Ay+c$ over $\mathbb F_2$ is $S_m$. It is attained by a decoder
      of locality one.
\item $L_1(m)=S_m+P_m$, and $L_1(m)\sim m^2/(2\ln m)$.
\end{enumerate}
\end{theorem}

\begin{proof}
\emph{Lower bound in (1).} Let $D(y)=Ay+c$ be universal for these trees.
The one-vertex tree gives a fixed point $y^*$, and
$D(y^*+z)=y^*+Az$, so after translation $D=A$ is linear. Fix
$t\in\{1,\ldots,m-1\}$ and put $N_t=\lfloor(m-1)/t\rfloor$. Consider the
tree consisting of a root $\rho$ and $N_t$ disjoint chains of
$t$ new vertices each, with the last vertex of each chain mapped to
$\rho$. Its order is $1+tN_t\le m$.
Let $\varphi$ be an embedding and $V_t=A^{t-1}(\bit^n)$. The root is fixed,
so $\varphi(\rho)\in V_t$. The $N_t$ children of $\rho$ are images under
$T^{t-1}$ of the first vertices of their paths, so their images lie in
$V_t$. These $1+N_t$ distinct vectors are all mapped by $A$ to
$\varphi(\rho)$. Every nonempty fiber of $A|_{V_t}:V_t\to A^t(\bit^n)$ is a
coset of $\ker(A|_{V_t})$, of size $2^{\operatorname{rk}A^{t-1}-\operatorname{rk}A^t}$.
Hence
\[
  \operatorname{rk}A^{t-1}-\operatorname{rk}A^t\ge\lceil\log(1+N_t)\rceil
  =|\{j\ge0:2^j\le N_t\}|=|\{j\ge0:2^jt\le m-1\}|.
\]
Summing over $t$ and exchanging the order of counting,
\begin{equation}\label{eq:rank-drop}
  n-\operatorname{rk}A^{m-1}\ge\sum_{j\ge0}\Bigl\lfloor\frac{m-1}{2^j}
  \Bigr\rfloor=S_m.
\end{equation}
The closed form of $S_m$ is the classical identity
$\sum_{j\ge0}\lfloor N/2^j\rfloor=2N-\pop(N)$.

\emph{Upper bound in (1).} For each $j\ge0$ with $M_j\ge1$, where
$M_j=\lfloor(m-1)/2^j\rfloor$, use a register $R_j$ with positions
$1,\ldots,M_j$, updated by $R_j[\tau]\leftarrow R_j[\tau+1]$ for $\tau<M_j$
and $R_j[M_j]\leftarrow0$. This decoder has locality one and $S_m$ bits.
For a vertex $x$ at depth $d$ with ranks $r_1,\ldots,r_d$ (notation of
Lemma~\ref{lem:path-code}), set $R_j[d-i+1]$ equal to bit $j$ of $r_i$, for
$1\le i\le d$, and all other positions to zero. To check that the assignment
fits, suppose bit $j$ of
$r_i$ is one. Then $r_i\ge2^j$, and $d-i+1\le s_i$ together with
$r_is_i\le s_{i-1}-1\le m-1$ give $d-i+1\le M_j$. Every rank has a one-bit,
so the largest position holding a one is $d$ for $d>0$. All positions are zero
exactly at the root. The ranks are read off position by position, so the
labeling is injective. One update shifts every position $\tau$ to
$\tau-1$ for $\tau>1$ and discards position one. This yields the
parent's label and fixes the label of the root.

\emph{Lower bound in (2).}
Each output of a locality-one decoder is a constant, a copy, or a
negation. Translation by a fixed point therefore gives a linear map
$A$ whose rows are zero or unit vectors $e_{\sigma(i)}$. For the
resulting partial map $\sigma$, the $i$-th coordinate of $A^t y$ is
$y_{\sigma^t(i)}$ if defined, and zero otherwise. For $t\ge n$,
every defined $\sigma^t(i)$ lies on a cycle. On the cycles themselves
$A$ acts by rotations, so all assignments there remain possible and
determine the remaining coordinates in $A^n(\bit^n)$. Consequently
\[
 V_\infty=\bigcap_{t\ge0} A^t(\bit^n)=A^n(\bit^n),\qquad
 \dim V_\infty=\sum_{i=1}^{q} c_i ,
\]
where $c_1,\ldots,c_q$ are the cycle lengths of $\sigma$.
Universality supplies a point of least period $Q_p$ for each prime
$p\le m$. It belongs to $V_\infty$ and its period is the least common
multiple of the periods of its cyclic words, each dividing the
corresponding $c_i$. Since $Q_p$ is a prime power, it divides some
$c_i$. Assign each prime $p\le m$ to one such cycle.
The prime powers assigned to a cycle of length $c$ are pairwise coprime
divisors of $c$, so their product divides $c$. Their sum is at most $c$ as well,
by repeated use of $uv\ge u+v$ for integers $u,v\ge2$. Thus $\dim V_\infty\ge
P_m$. Since $\dim V_\infty\le
\operatorname{rk}A^{m-1}$, \eqref{eq:rank-drop} applied to the tree targets
gives $n\ge S_m+P_m$.

\emph{Upper bound in (2).} Add to the registers of (1) one ring of $Q_p$
bits for each prime $p\le m$, updated by cyclic rotation. For a cycle
length $\ell\le m$ and each $p$, let $e=v_p(\ell)$ be the exponent of $p$
in $\ell$. If $e\ge1$, repeat the block consisting of one $1$ and $p^e-1$
zeros around the $p$-ring. This is possible since $p^e\mid Q_p$,
and the resulting word has least period $p^e$. If $e=0$ use the
all-zero word.
Independently on each ring, choose this word or its complement.
The tuple has least period $\ell$ by the least common multiple formula.
Rotation preserves Hamming weight. A complement changes that weight
except when $p^e=2$, so at most one binary choice can fail to separate
orbits. There are at least $2^{\pi(m)}$ fixed tuples and at least
$2^{\pi(m)-1}$ orbits of each least period $\ell\ge2$, where $\pi(m)$
counts the primes up to $m$.

These counts suffice for the at most $\lfloor m/\ell\rfloor$ components
of a given cycle length. Indeed $2^{\pi(m)}\ge m$ holds directly for
$2\le m\le7$. For $2^j\le m<2^{j+1}$ with $j\ge3$, Bertrand's postulate~\cite{HardyWright} and $\pi(8)=4$ give $\pi(m)\ge\pi(2^j)\ge j+1$.
Give each component its own orbit. Label
a state at depth $d$ entering its cycle at index $p$ by the ring tuple at
phase $[p-d]_\ell$ together with the tree registers of the path from $c_p$.
The ring tuple determines the component and the phase.
The registers recover $d$ and the ranks, so the phase and $d$ identify
$c_p$ and the ranks identify the state. Updating rotates the rings
and shifts the registers. Hence $L_1(m)\le S_m+P_m$.

\emph{Asymptotics.} $S_m\le2m$. For $p>\sqrt m$, $Q_p=p$, so
$\sum_{p\le m}p\le P_m\le\sum_{p\le m}p+m\,\pi(\sqrt m)$, and
$\sum_{p\le m}p\sim m^2/(2\ln m)$ by the prime number theorem and partial
summation~\cite{HardyWright}.
\end{proof}

\section{Two inputs suffice for the optimal leading constant}\label{sec:logic}

The registers in the preceding section use one position for each
remaining step. A binary counter would save space, but even a single
borrow can depend on many lower bits. We instead choose a trajectory
ending at a fixed point and use its last $M+1$ states as a countdown
of length $M$. The time spent internally on an increment is immaterial.
This observation lets us store almost all the data on a string of copies.

\subsection{Synchronous circuits and their layout}\label{ssec:layout}

A logical network is a directed graph of gates, all updated simultaneously
from the values at their predecessors. Each update takes one tick.
We use two versions. In the first, each gate computes a Boolean function
of at most two inputs. In the second, it computes $\E$ on one, two, or
three distinct predecessors. In both versions the fan-out is at most
two. Circuits to be implemented on undirected graphs have no loops
or parallel arcs. We write $P$ for their simultaneous logical map.

A layered circuit of depth $a$ has inputs in $V_0$, outputs in $V_a$,
and arcs only between successive layers. We close the circuit by
feeding outputs back to the input gates along specified return paths.
Every elementary operation we use preserves the all-zero word. In
particular, $\E(x)=x$, $\E(x,y)=x\oplus y$, and
\begin{equation}\label{eq:basis}
 \E(x,y,y)=x\land\neg y,\qquad
 \E(x,z,z)=x\land y\quad\text{for }z=x\oplus y.
\end{equation}
Repeated arguments are supplied by distinct copies. For the second
identity, compute $z$ and a copy of $x$ in parallel, then make two
copies of $z$ and delay $x$ once more. This respects the fan-out
bound. A marker bit $\mk$ equal to one on a valid word gives the
complement of a bit $x$ as $\mk\oplus x$, while the absent word
$\zero$ still maps to zero.

We use standard copying and synchronization
techniques~\cite{Wegener1987,HKP1984}. A stage of $O(w)$ operations
with a bounded number of uses per signal takes $O(w)$ gates and
constant depth in either version. Binary copy trees distribute a
signal to $O(w)$ destinations in $O(\log(w+1))$ layers. Carrying the
other signals through these layers takes $O(w\log(w+1))$ gates.
Consequently $O(\log(w+1))$ bounded-use stages and a constant number
of broadcasts have total size $O(w\log(w+1))$ and depth $O(\log(w+1))$,
including all delays. We use a final copy layer if necessary so that
the last layer consists exactly of distinct designated outputs.

\paragraph{Prefix computations}
For a bit array $j_0,\ldots,j_{w-1}$, recursive
doubling~\cite{KS1973,LF1980} computes the prefix conjunctions.
Start with $p_i^{(0)}=j_i$ and put
\begin{equation}\label{eq:clock-prefix-recurrence}
 p_i^{(a+1)}=
 \begin{cases}
 p_i^{(a)},&i<2^a,\\
 p_i^{(a)}\land p_{i-2^a}^{(a)},&i\ge2^a .
 \end{cases}
\end{equation}
At stage $a$ the conjunction covers the last $\min\{2^a,i+1\}$
positions ending at $i$. Each entry has at most two uses per stage,
and $\lceil\log w\rceil$ stages suffice. This supplies all carries
of an increment. On valid words the low carry is $\mk=1$ and the carry into position
$i>0$ is the conjunction of all lower bits. On the absent word all
carries vanish.

\subsection{A serial countdown}\label{sec:timer}

Set $g(q)=\log(q+2)\log\log(q+4)$ for $q\ge1$.

\begin{lemma}[Serial countdown]\label{lem:serial}
For every $q\ge1$ there is a network $\mathcal N_q$ of fan-in and
fan-out at most two with $q+O(g(q))$ gates and an initial configuration
$\eta_q$ whose first visit to the fixed configuration $\zero$ occurs at a
time $\tau_q$ satisfying
\[
           2^q<\tau_q\le 2^q\,\mathrm{poly}(q).
\]
All but $O(g(q))$ gates form a directed path of unary copies, each
with one successor, ending at a further unary gate. The same bounds
hold using only Exactly-One gates of arity one, two, or three, with
fan-out at most two. Both networks are constructible in polynomial
time in $q$.
\end{lemma}

\begin{proof}
A circulating control word visits the data bits one at a time
(Figure~\ref{fig:serial}).
The two return times will be coprime, so successive visits scan
all the bits in a fixed order.

\emph{One visit.}
For an odd ${\Ld}\ge\max\{3,q\}$, let $w=2+\lceil\log {\Ld}\rceil$.
The control word $z$ is absent if $z=\zero\in\bit^w$ and present
if $z=(1,i,c)$, with index $0\le i<{\Ld}$ and carry $c\in\bit$.
A layered circuit $\Phi$ maps a data bit and a control word to
$(y,z^+)=\Phi(x,z)$. It satisfies $\Phi(x,\zero)=(x,\zero)$.
For a present word, put $v=c\land x$ and set
\[
  y=x\oplus c,\qquad
  z^+=\begin{cases}
  (1,i+1,v),&i<{\Ld}-1,\\
  (1,0,1),&i={\Ld}-1,\ v=0,\\
  \zero,&i={\Ld}-1,\ v=1.
  \end{cases}
\]

\emph{Layout.}
Write $\mk$ for the marker, $i_0,\ldots,i_{w-3}$ for the bits of the
index (least significant first), and $c$ for the carry. Let
$\epsilon_j\in\bit$ be bit $j$ of ${\Ld}-1$. The circuit $\Phi$ computes
the following signals in four stages. Every arc joins consecutive
layers, and every signal not consumed in a layer is carried to the
next by a unary copy.
\begin{enumerate}
\item \emph{Literals and carry-in.} Put
  $\theta_j=i_j$ if $\epsilon_j=1$ and $\theta_j=\mk\oplus i_j$ if
  $\epsilon_j=0$. Put $\kappa_0=\mk$, and let $v=c\land x$.
\item \emph{Equality and carries.} A balanced conjunction tree gives
  $\mathrm{eq}=\bigwedge_j\theta_j$. In parallel,
  recursion~\eqref{eq:clock-prefix-recurrence} on
  $(\mk,i_0,\ldots,i_{w-4})$ gives the carries
  $\kappa_j=\mk\land i_0\land\cdots\land i_{j-1}$ for $j\ge1$.
\item \emph{End-of-scan flag.} Put $e=\mk\land\mathrm{eq}$, and
  broadcast $e$ to its $w$ uses by a binary copy tree.
\item \emph{Outputs.} Set $i_j'=(i_j\oplus\kappa_j)\land\neg e$,
  $\mk'=\mk\land\neg(e\land v)$, $c'=v\oplus e$ and $y=x\oplus c$.
\end{enumerate}
Every gate computes $x\oplus y$, $x\land y$, $x\land\neg y$ or a copy.
In the Exactly-One basis these are realized by~\eqref{eq:basis} with
constant size and depth. Copy trees keep the fan-out at most two. Each
stage has $O(w)$ gates per layer and $O(\log w)$ layers, so $\Phi$ has
$O(w\log w)$ gates and depth $\aP=O(\log w)$, $\aP\ge1$, in either basis.

The proof uses three invariants of this layout.
\begin{itemize}
\item[(I1)] \emph{Zero preservation.} Each gate function maps the
  all-zero input to zero. Hence, if every gate of layer $V_0$ is zero
  at tick $t$, every gate of layer $V_h$ is zero at tick $t+h$.
\item[(I2)] \emph{Present words.} For $z=(1,i,c)$, we have
  $\mathrm{eq}=\ind\{i={\Ld}-1\}$, and the $\kappa_j$ are the carries of
  $i+1$. If $e=0$ the outputs are $(1,i+1,v)$. If $e=1$ and $v=0$
  they are $(1,0,1)$. If $e=1$ and $v=1$ they are $\zero$. In every
  case $y=x\oplus c$, as required.
\item[(I3)] \emph{Absent word.} For $z=\zero$, every $\theta_j$ with
  $\epsilon_j=0$ equals zero. Such a $j$ exists, because ${\Ld}-1\ge2$ is
  even. Hence $\mathrm{eq}=e=0$, and all $\kappa_j=0$ since
  $\kappa_0=\mk=0$. So $i'=0$, $\mk'=0$ and $c'=v=c\land x=0$, while
  $y=x$. This proves $\Phi(x,\zero)=(x,\zero)$.
\end{itemize}
The formulas also define $\Phi$ on words that are neither present nor
absent. The countdown never reaches such words, since by (I2) and (I3)
the present and absent words are closed under $\Phi$.

\emph{Feedback.}
Choose the first admissible odd ${\Ld}$ for which ${\Ld}\ge \aP+2$.
Since $\aP=O(\log w)$, this gives ${\Ld}=q+O(1)$ and the choice is effective.
Let ${\Lc}$ be the smallest power of two greater than $\aP$.
Close the data path through $\nu={\Ld}-\aP-1\ge1$ copies and each control
path through ${\Lc}-\aP-1$ copies. The former inputs are unary gates.
The circuit and control paths together cost $O(w\log w+w{\Lc})=O(g(q))$
gates, as ${\Lc}\le2\aP$. The data path has $\nu=q+O(g(q))$ copies.

\begin{figure}[!htbp]
\centering
\begin{hostdiagram}
\begin{tikzpicture}[x=1cm,y=1cm,>=stealth,
  bx/.style={draw,rounded corners=2pt,align=center,minimum height=16mm,
             minimum width=34mm,inner sep=4pt,font=\small},
  ar/.style={->,semithick}]
\node[bx] (phi) at (0,0) {Layered circuit $\Phi$\\depth $\aP$};
\coordinate (xin)  at ([yshift=4mm]phi.west);
\coordinate (zin)  at ([yshift=-4mm]phi.west);
\coordinate (yout) at ([yshift=4mm]phi.east);
\coordinate (zout) at ([yshift=-4mm]phi.east);
\draw[ar] (yout) -- ++(1.2,0) -- ++(0,1.1) -| ([xshift=-12mm]xin) -- (xin);
\draw[ar] (zout) -- ++(1.2,0) -- ++(0,-1.1) -| ([xshift=-12mm]zin) -- (zin);
\node[font=\small,fill=white,inner sep=2pt] at (0,1.5)
  {data line: $\nu=\Ld-\aP-1$ unary copies};
\node[font=\small,fill=white,inner sep=2pt] at (0,-1.5)
  {control loop: $\Lc-\aP-1$ copies of a $w$-bit word};
\node[font=\scriptsize,anchor=south east] at (xin) {$x_t$};
\node[font=\scriptsize,anchor=north east] at (zin) {$z_t$};
\node[font=\scriptsize,anchor=south west] at (yout) {$y$};
\node[font=\scriptsize,anchor=north west] at (zout) {$z^+$};
\end{tikzpicture}
\end{hostdiagram}
\caption{The serial countdown of Lemma~\ref{lem:serial}. A data bit
returns to the input of $\Phi$ after $\Ld$ ticks and the control word
after $\Lc$ ticks. Since $\Ld$ is odd and $\Lc$ is a power of two,
successive visits of the control word scan all data cells in a fixed
order. Only the data line contributes to the leading term.}
\label{fig:serial}
\Description{A layered circuit with two feedback loops: a long data
line of unary copies above it and a short control loop below it.}
\end{figure}
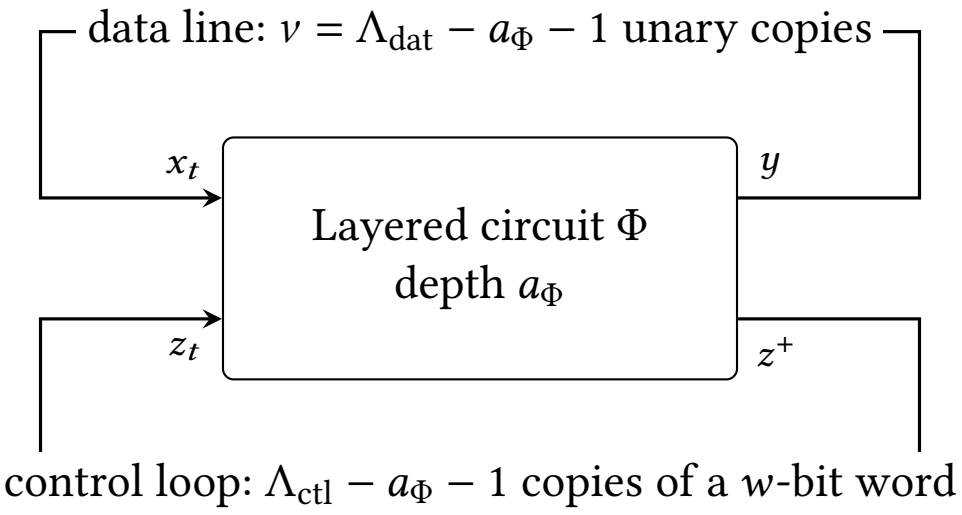

In $\eta_q$ start with $z_0=(1,0,1)$ at the control inputs and zeros elsewhere.
Write $(x_t,z_t)$ for the input values at tick $t$.
The outputs at tick $t+\aP$ are $\Phi(x_t,z_t)$, since each arc of the
open circuit goes from one layer to the next. Hence
\begin{equation}\label{eq:serial-return}
          (x_{t+{\Ld}},z_{t+{\Lc}})=\Phi(x_t,z_t) \qquad(t\ge0).
\end{equation}
Zero initialization of all other gates and zero preservation give
$x_t=0$ for $0\le t<{\Ld}$ and $z_t=\zero$ for $0<t<{\Lc}$.

\emph{Counting and extinction.}
By~\eqref{eq:serial-return}, a present word visits the inputs at
$t=\beta {\Lc}$ with index $[\beta]_{\Ld}$ until it disappears. Every other
control input is zero. Regard the residues of $t$ modulo ${\Ld}$ as
data cells. An absent control copies the current cell unchanged.
Since $\gcd({\Ld},{\Lc})=1$, every block of ${\Ld}$ visits scans the cells
$[i{\Lc}]_{\Ld}$, $0\le i<{\Ld}$, in that order. Assign digit $i$ to cell
$[i{\Lc}]_{\Ld}$. Each block starts with carry one and implements an
ordinary binary increment, least significant digit first.

Starting from zero, the $2^{\Ld}$-th block clears every digit and
removes the control at its last visit, at time $t_*=({\Ld}\,2^{\Ld}-1)\,{\Lc}$.
The control input is still present at $t_*$. Since $\zero$ is fixed,
the network cannot have reached it earlier. After this visit
$z_t=\zero$ for all $t>t_*$. For each residue, the last write in the
final block is zero and all subsequent visits to that cell with
absent control copy zero. Thus also $x_t=0$ for every $t>t_*$.
All gates are then zero within a further $\max\{{\Ld},{\Lc}\}$ ticks, by
propagation through the layers and the return paths. Consequently
\[
     2^q\le t_*<\tau_q\le t_*+1+\max\{{\Ld},{\Lc}\}
            \le 2^q\,\mathrm{poly}(q).
\]
\end{proof}

\paragraph{Extracting a countdown}\label{par:suffix}
If $U^\tau(\eta)$ is the first visit to a fixed point, all the
configurations up to and including that visit are distinct. Indeed,
a repetition at $i<j\le\tau$ would give an earlier visit at
$i+\tau-j$. For every $M\le\tau$ the map
\begin{equation}\label{eq:timer-countdown-states}
         i\longmapsto U^{\tau-i}(\eta),\qquad 0\le i\le M,
\end{equation}
therefore embeds $\mathcal D^{(M)}$ exactly. We will apply this
observation in both logical and physical time.

\subsection{A programmable clock}\label{sec:clock}

For a cycle we must control the least return time of the entire
configuration. We design a circuit with two possible lap durations
and give a single arithmetic argument for both implementations.

\begin{figure}[!htbp]
\centering
\begin{hostdiagram}
\begin{tikzpicture}[x=1.05cm,y=1cm,>=stealth,
  cl/.style={draw,rounded corners=2pt,align=center,
    minimum height=10mm,inner sep=4pt,font=\small},
  ar/.style={->,semithick}]
  \node[cl,fill=black!8] (r) at (0,0) {Register\\$(\mk,j,h,s)$};
  \node[cl] (u) at (3.45,0) {Increment, compare\\and split};
  \node[cl,minimum width=12mm] (s) at (6.45,.95) {$\sw$};
  \node[cl,minimum width=12mm] (l) at (6.45,-.95) {$\lw$};
  \node[cl,fill=black!8] (b) at (8.35,-.95) {$\bset$};
  \draw[ar] (r)--(u);
  \node[font=\scriptsize,anchor=south] at (3.45,.60) {Ordinary layers $V_1,\ldots,V_d$};
  \draw[ar] (u.east) to[out=20,in=180] (s.west);
  \draw[ar] (u.east) to[out=-20,in=180] (l.west);
  \draw[ar] (l)--(b);
  \draw[ar] (s.east)--(9.60,.95)--(9.60,1.95)--(-1.35,1.95)
       --(-1.35,.17)--([yshift=1.7mm]r.west);
  \draw[ar] (b.east)--(9.60,-.95)--(9.60,-2.05)--(-1.35,-2.05)
       --(-1.35,-.17)--([yshift=-1.7mm]r.west);
  \node[font=\small,fill=white,inner sep=3pt] at (4.8,1.95)
       {Short return};
  \node[font=\small,fill=white,inner sep=3pt] at (4.8,-2.05)
       {Long return};
  \node[font=\scriptsize,anchor=south] at (8.35,-.36) {special copy};
\end{tikzpicture}
\end{hostdiagram}
\caption{One lap of the clock. Only one path carries a word.
The copies $\bset$ add one tick in a logical network.
Section~\ref{sec:fast} implements them in one physical update.}
\label{fig:clock-architecture}
\Description{The register feeds a circuit that increments, compares and splits. The short output returns directly to the register. The long output passes through a special-copy layer before returning.}
\end{figure}
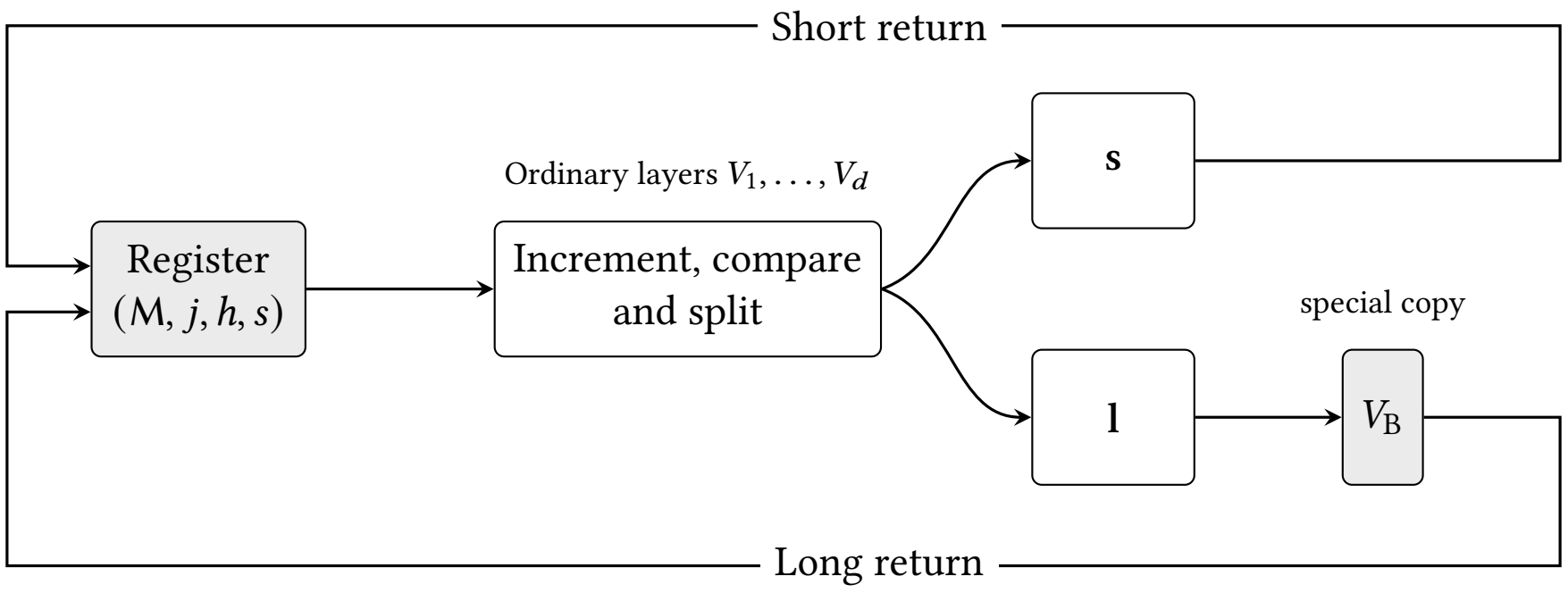

\paragraph{Register and paths}
A valid word is $\rw=(\mk,j,h,s)$ with $\mk=1$, $0\le j\le h<2^k$
and $0\le s\le h$. Each integer field occupies $k$ bits.
The absent word is $\zero$. From a valid word compute
\begin{equation}\label{eq:lap}
 j'=\remn{j+1}{h+1},\qquad e=\ind\{j<s\},\qquad
 \yw=(\mk,j',h,s).
\end{equation}
Using the \emph{old} index $j$, route the new word onto exactly one
of the two paths by componentwise masking,
\begin{equation}\label{eq:split}
         \sw=\yw\land\neg e,\qquad \lw=\yw\land e .
\end{equation}
Both outputs vanish on the absent input. Write $w=1+3k$. The final
layer consists of the output gates $\sset=\{S_i^{\rm out}\}_{i=1}^w$ and
$\lset=\{L_i\}_{i=1}^w$ for the two words. Each $L_i$ feeds just
one copy $B_i$. Put $\bset=\{B_i\}_{i=1}^w$. The register gate $v_i$
computes the XOR of $S_i^{\rm out}$ and $B_i$ (Figure~\ref{fig:clock-architecture}).

\paragraph{Layout and timing}
To increment, XOR each bit with its incoming carry and clear the
result when $j=h$. A balanced conjunction of the bits
$\mk\oplus(j_i\oplus h_i)$ tests equality. To compare $j$ and $s$,
summarize each block by equality and less-than flags
$(\epsilon,\lambda)$. For one bit they are $\mk\oplus(j_i\oplus s_i)$
and $s_i\land\neg j_i$. Adjacent high and low blocks $H,J$ combine as
\begin{equation}\label{eq:clock-combine-comparison}
 (\epsilon,\lambda)=
 (\epsilon_H\land\epsilon_J,\,
   \lambda_H\oplus(\epsilon_H\land\lambda_J)).
\end{equation}
The two terms of the XOR are mutually exclusive on valid inputs.
A balanced tree of these operations gives $e$. The only broadcasts
are the marker, the equality flag and the selector. Thus, for either
basis, the layout has
\begin{equation}\label{eq:clock-layout-bounds}
   O(k\log(k+1))\ \text{gates},\qquad
   d=O(\log(k+1))\ \text{layers before feedback}.
\end{equation}
The depth $d$ depends on the basis and the fixed layout, never on
the target period. All outputs have a single successor.

Write $\widehat{\rw}$ for a logical configuration with word $\rw$
on the register and zero elsewhere. From this state, only layer
$V_t$ can be active at tick $t$ for $0\le t\le d$, by induction
using zero preservation. At tick $d$ only the selected outputs can
be active. The next tick puts $\yw$ on the register if $e=0$, or
on $\bset$ if $e=1$. In the second case one more tick returns it
to the register. All other gates are zero at each return, and the
register marker vanishes strictly between returns. Thus
\begin{equation}\label{eq:ordinary-round}
             P^{d+1+e}(\widehat{\rw})=\widehat{\yw}.
\end{equation}

\begin{lemma}[Consecutive lap durations]\label{lem:long}
Suppose distinct valid words have distinct boundary configurations
and a lap sends the boundary of $\rw$ to that of $\yw$ in $D+e$
steps, for a fixed integer $D\ge1$. Suppose a marker is one at
boundaries and zero strictly between them. Then every integer
$D^2\le\ell\le m$ is a least period.
\end{lemma}
\begin{proof}
Write $\ell=rD+s$ with $0\le s<D\le r$. Start at $(1,0,r-1,s)$.
The fields fit since $s\le r-1<\ell\le m\le 2^k$.
At the $i$-th return, $0\le i\le r$, the elapsed time and word are
\[
 t_i=iD+\min\{i,s\},\qquad
 \rw_i=(1,\remn{i}{r},r-1,s).
\]
Indeed, the first $s$ laps are the long ones. The full boundary
returns at $t_r=\ell$. The marker excludes a return inside a lap,
and the index excludes the earlier boundaries.
\end{proof}

\subsection{The binary decoder}

\begin{theorem}[Two inputs per output]\label{th:binary}
An $m$-universal decoder with locality and fan-out at most two exists
on $\tfrac12 b^2+O(b\,g(b))$ bits, of which all but $O(b\,g(b))$
are updated by copies. In particular
\[
     L_2(m)=\tfrac12 b^2+O(b\,g(b)),
     \qquad L_2(m)\sim\tfrac12 b^2 .
\]
\end{theorem}
\begin{proof}
Use the binary versions of the circuits above and take a disjoint
union implementing the factors of Lemma~\ref{lem:path-code}.
A fixed bit copies itself. For a countdown of length $M$ take
$q=\lceil\log(M+1)\rceil$ and use Lemma~\ref{lem:serial} and
\eqref{eq:timer-countdown-states}. For the clock, apply
Lemma~\ref{lem:long} to \eqref{eq:ordinary-round} with $D=d+1$.
For each remaining length $\ell<D^2$ up to $m$, a ring of $\ell$
copies with a single active bit suffices. All unused modules stay
zero, and witness orbits of distinct least periods are disjoint.
The entire clock takes $O(k\log(k+1)+D^4)=O(k\log(k+1))$ gates.

By Remark~\ref{rem:path-widths}, the depth countdown and the branch
countdowns use
\[
 k+\sum_{j=0}^{k-1}(k-j)+O(k\,g(k))=\tfrac12 b^2+O(b\,g(b))
\]
gates in total. The noncopy gates, the fixed bits and the clock
each cost $O(k\,g(k))$ gates at most. The matching leading lower
bound follows from Theorem~\ref{th:intrinsic}, since
$b\log b=O(b\,g(b))$.
\end{proof}

\section{Undirected implementation of logical gates}\label{sec:gadget}

We now implement the Exactly-One versions of the preceding networks
on undirected graphs. A graph is \emph{subcubic} when every degree is
at most three. On such graphs \eqref{eq:local} amounts to padding
the open neighbourhood by zeros. We will supply these zeros internally
when we complete the graph. The identities
\begin{equation}\label{eq:transmitter-identities}
             \E(x,0,0)=x,\qquad \E(0,y,y)=0
\end{equation}
explain how a pair of neighbours can transmit a pulse without
disturbing its source.

Let $\mathcal C=(W,A)$ be a closed directed circuit of Exactly-One
gates of arity one to three and fan-out at most two, with no loops
or parallel arcs. Write $P$ for its logical update, $H$ for the
subcubic implementation, $Q=F_H$ for one physical update, and
$\code:\bit^W\to\bit^{V(H)}$ for the encoding. As in the
composition method of R{\'i}os-Wilson and
Theyssier~\cite{RiosWilsonTheyssier2024II}, we prescribe compatible
histories on the entire graph, including both ends of each edge.

\subsection{The interface}

Each ordinary logical gate has its own set of private physical vertices,
including at least four \emph{transmitters}. To represent an outgoing
logical arc, reserve a pair of transmitters in the source. Different
arcs have disjoint pairs. Each transmitter has one neighbour inside
its gadget and, if reserved, exactly two downstream neighbours in the
receiving gadget. An unused transmitter simply has degree one.

At the beginning and end of an ordinary five-step advance,
all transmitters of a gate encode its logical bit. At the four
intermediate times they must be zero. The two receiving neighbours
of a transmitter will have equal values at times $0,1,2,3$ and both
be zero at time $4$. A transmitter's internal neighbour will be zero
at times $0,1,2,3$ and carry the new logical bit at time $4$.
Consequently the reciprocal influence is harmless by
\eqref{eq:transmitter-identities}. Equality of the two receiving
neighbours alone would not suffice, since $\E(1,1,1)=0$. Timing is
essential. We now construct gadgets satisfying the full interface.

\subsection{Gates with two or three inputs}

\begin{figure}[!htbp]
\centering
\begin{hostdiagram}
\begin{tikzpicture}[x=1.46cm,y=.73cm,
  gv/.style={circle,draw,minimum size=8.5mm,inner sep=0pt,font=\small},
  tx/.style={gv,fill=black!13},
  comp/.style={gv,very thick},
  ed/.style={semithick}]
  \node[tx] (b1) at (-3.15,0) {$B_1$};
  \node[tx] (a1) at (-1.40,0) {$A_1$};
  \node[tx] (a2) at (1.40,0) {$A_2$};
  \node[tx] (b2) at (3.15,0) {$B_2$};
  \foreach \j/\sgn in {0/1,1/-1}{
    \node[comp] (p\j) at (0,2.50*\sgn) {$K_{\j}$};
    \foreach \i/\side in {1/-1,2/1}{
      \node[gv] (r\i\j) at (1.40*\side,1.45*\sgn) {$R_{\i\j}$};
      \node[gv] (s\i\j) at (3.15*\side,1.45*\sgn) {$S_{\i\j}$};
      \node[gv] (c\i\j) at (2.275*\side,2.75*\sgn) {$C_{\i\j}$};
      \node[tx] (u\i\j) at (2.275*\side,4.05*\sgn) {$U_{\i\j}$};
      \draw[ed] (a\i)--(r\i\j)--(p\j);
      \draw[ed] (b\i)--(s\i\j)--(c\i\j)--(r\i\j);
      \draw[ed] (c\i\j)--(u\i\j);
    }
  }
  \node[anchor=east,font=\small] at (-3.7,3.05) {half $0$};
  \node[anchor=east,font=\small] at (-3.7,-3.05) {half $1$};
  \node[anchor=north,font=\scriptsize] at (0,-.25) {incoming pairs};
\end{tikzpicture}
\end{hostdiagram}
\caption{Two-input gadget with 18 private vertices and four incoming
transmitters ($A_1,B_1,A_2,B_2$). The two mirror halves share the
incoming pairs. Both $K_0$ and $K_1$ compute the same bit. Shading denotes
transmitters. All edges are undirected.}
\label{fig:binary-gadget-full}
\Description{Two mirror-image halves of a binary gadget. Four shared incoming transmitters feed the corresponding R and S receivers in both halves. Each K vertex is adjacent to both R receivers. Each C vertex joins its R and S receivers to its U transmitter.}
\end{figure}
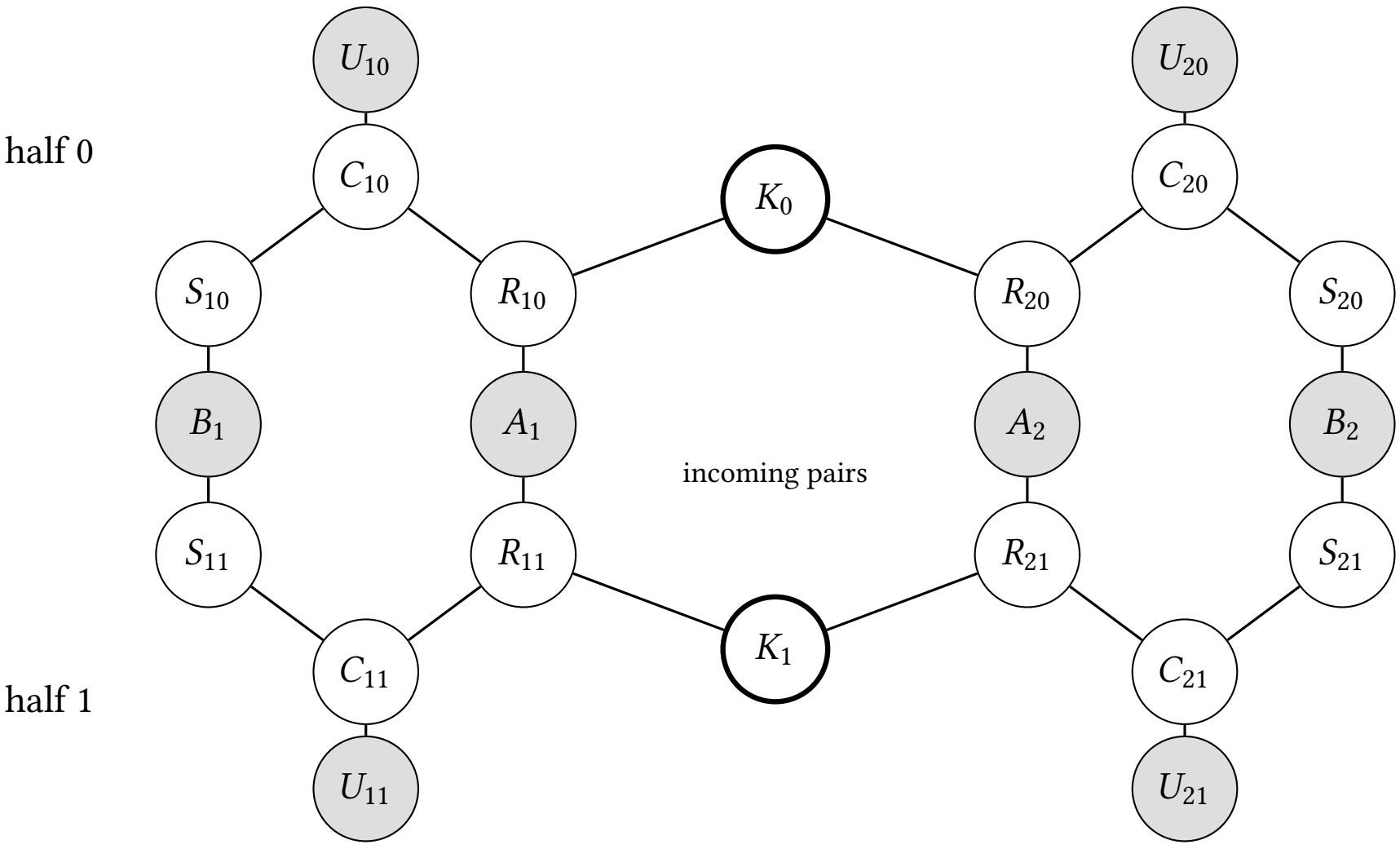

Consider a gate of arity $r\in\{2,3\}$, whose $i$-th incoming arc
uses transmitters $A_i,B_i$ of the source. These vertices already
exist and belong to that source, not to the receiving gadget.
Introduce two halves indexed by $j=0,1$. Each half has a computation
vertex $K_j$ and, for each input $i$, four private vertices
$R_{ij},S_{ij},C_{ij},U_{ij}$. Add the edges
\begin{equation}\label{eq:edges}
 A_iR_{ij},\ B_iS_{ij},\ R_{ij}K_j,\
 R_{ij}C_{ij},\ S_{ij}C_{ij},\ C_{ij}U_{ij}.
\end{equation}
Here and throughout the description of physical graphs $uv$
denotes the undirected edge $\{u,v\}$.
The $U_{ij}$ are the new transmitters. The $R_{ij}$ receive
the inputs for computation at $K_j$, and their parallel receivers
$S_{ij}$ prevent premature activation of the collectors $C_{ij}$.
The two halves ensure that each incoming transmitter has two
downstream neighbours. Figure~\ref{fig:binary-gadget-full} shows
the complete two-input version. The ternary gate adds one input
branch in each half.

Each half has $1+4r$ private vertices, hence the whole gate has
$2+8r$ vertices and $2r\ge4$ transmitters.
The vertices $R_{ij}$, $C_{ij}$, $S_{ij}$ and $K_j$ have degrees
$3$, $3$, $2$ and $r$, respectively. Each $U_{ij}$ has one internal neighbour, $C_{ij}$.
In update equations a vertex name also denotes its bit, with a prime
for the next value. The local code of a bit $\xi$ is
\begin{equation}\label{eq:multi-gate-code}
             R_{ij}=S_{ij}=U_{ij}=\xi,\qquad C_{ij}=K_j=0.
\end{equation}
The code includes the receivers because they too carry the new
logical bit after each evaluation.

\subsection{Unary gates}

The path-and-leaf structure used below is an adaptation of the
directional wire for the Exactly-One rule introduced by
Goles et al.~\cite[Proposition~3 and Figure~12 of the arXiv version]{GAMRW2021}.
We equip two copies of this wire with an output interface
compatible with the other gadgets, so as to obtain a uniform
five-step implementation that also supports feedback.

\begin{figure}[!htbp]
\centering
\begin{hostdiagram}
\begin{tikzpicture}[x=1.92cm,y=1cm,
    gv/.style={circle,draw,minimum size=8.5mm,inner sep=0pt,font=\small},
    tx/.style={gv,fill=black!13},ed/.style={semithick}]
  \node[tx] (x0) at (0,0) {$W$};
  \foreach \h [evaluate=\h as \prev using int(\h-1)] in {1,2,3,4}{
    \node[gv] (x\h) at (\h,0) {$X_\h$};
    \node[gv] (y\h) at (\prev,-1.15) {$Y_\h$};
    \draw[ed] (x\prev)--(x\h);
    \draw[ed] (x\prev)--(y\h);
  }
  \node[tx] (u) at (5,.55) {$U$};
  \node[tx] (up) at (5,-.55) {$U'$};
  \draw[ed] (x4)--(u);
  \draw[ed] (x4)--(up);
\end{tikzpicture}
\end{hostdiagram}
\caption{One half of the unary gadget (ten private vertices).
Each leaf $Y_h$ is attached to $X_{h-1}$. The other half has its own
incoming transmitter and private vertices, yielding 20 private
vertices in total.}
\label{fig:unary-half}
\Description{A path from the incoming transmitter W through X1 to X4. Each predecessor of Xh also has a leaf Yh. X4 has two output transmitters U and U prime.}
\end{figure}
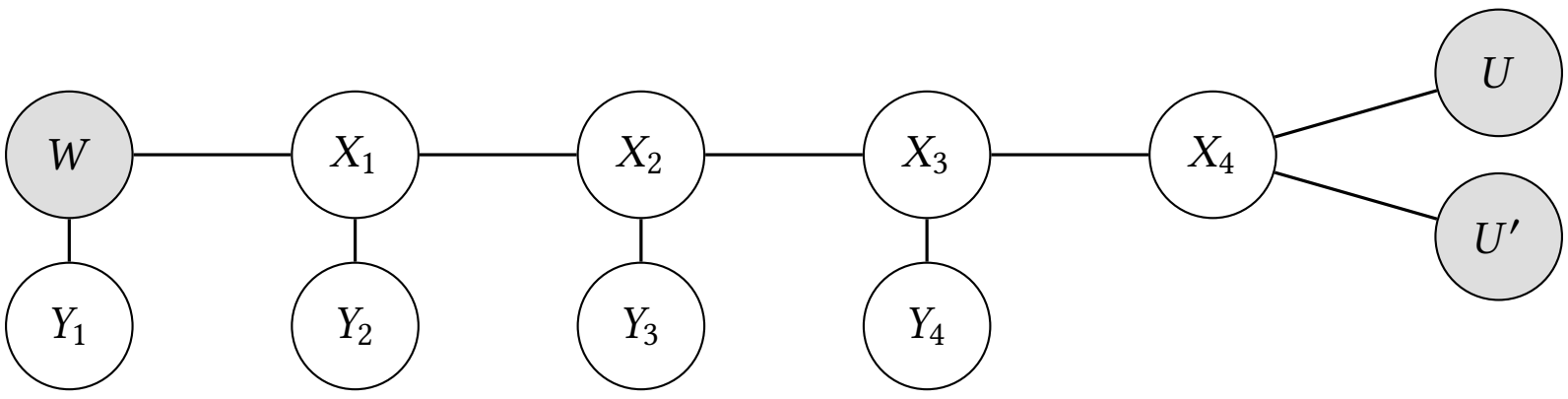

For a unary gate with incoming pair $W_0,W_1$, construct one half
for each $W=W_j$. Write $X_0=W$ and introduce the eight vertices
$X_1,\ldots,X_4,Y_1,\ldots,Y_4$ and two transmitters $U,U'$.
Add edges $X_{h-1}X_h$ and $X_{h-1}Y_h$ for $1\le h\le4$, and
$X_4U,X_4U'$. Notice that $Y_h$ is attached to $X_{h-1}$, not
to $X_h$. The pair of equal outputs from each $X_{h-1}$
cancels the backward signal and permits the input pulse to
advance along the chain (Figure~\ref{fig:unary-half}).

Each half has ten private vertices. The complete gadget has
four transmitters. All $X_h$ have degree three and all $Y_h$
have degree one. The local encoding of a bit $\xi$ is
\begin{equation}\label{eq:unary-gate-code}
                  X_h=Y_h=0,\qquad U=U'=\xi
\end{equation}
in both halves. Define the global encoding $\code$ by
using \eqref{eq:multi-gate-code} and \eqref{eq:unary-gate-code}
on the disjoint private vertices of every logical gate.
It is injective because the transmitters record the logical bits,
and $\code(\zero)=\zero$.

\subsection{Why the gates compose on undirected edges}\label{sec:compose}

\begin{lemma}[Five-step implementation]\label{lem:five}
For every circuit $\mathcal C$ as above, the ordinary
construction gives a finite simple subcubic graph $H$ with
$|V(H)|\le26|W|$ and an injection
$\code:\bit^W\to\bit^{V(H)}$ such that, with $Q=F_H$,
\begin{equation}\label{eq:five}
                    Q^5(\code(\xi))=\code(P(\xi))
\end{equation}
for every $\xi\in\bit^W$. In addition, for every transmitter $u$,
\[
       (Q^t(\code(\xi)))_u=0 \qquad (t=1,2,3,4).
\]
\end{lemma}

\begin{proof}
A unary, binary or ternary gadget has $20$, $18$ or $26$
private vertices, respectively. Transmitters gain either no external neighbours or
two distinct external neighbours. The remaining vertices have
degree at most three. The private vertex sets and the reserved
transmitter pairs are disjoint, so no loop or parallel edge is
introduced.

To prove the dynamical assertion, fix an arbitrary logical configuration
$\xi$. For gate $v$ write $\xi_v$ for its old bit, $x_i$ for its
predecessors' old bits, and $g_v=(P(\xi))_v=\E(x_1,\ldots,x_r)$
for its new bit.
We prescribe six configurations, at times $0,\ldots,5$, on the whole
physical graph. Every occurrence of an incoming transmitter is
a reference to a vertex of its source gadget. Thus the prescriptions
assign exactly one value to each physical vertex.

\emph{Multi-input gates.}
Writing $g=g_v$, we prescribe the following trajectory for each
branch $(i,j)$. Time increases down the rows.
\[
\begin{array}{@{}cccccc@{}}
\toprule
t & R_{ij} & S_{ij} & K_j & C_{ij} & U_{ij}\\
\midrule
0 & \xi_v & \xi_v & 0 & 0 & \xi_v\\
1 & x_i & x_i & 0 & 0 & 0\\
2 & 0 & 0 & g & 0 & 0\\
3 & g & 0 & 0 & 0 & 0\\
4 & 0 & 0 & 0 & g & 0\\
5 & g & g & 0 & 0 & g\\
\bottomrule
\end{array}
\]
The non-transmitter equations, with primed variables denoting the
next physical state, are
\[
\begin{aligned}
 R_{ij}'&=\E(A_i,K_j,C_{ij}), & S_{ij}'&=\E(B_i,C_{ij}),\\
 K_j'&=\E(R_{1j},\ldots,R_{rj}), & C_{ij}'&=\E(R_{ij},S_{ij},U_{ij}).
\end{aligned}
\]
The incoming transmitters carry $x_i$ at time zero and vanish
at times one through four. Let $s=\sum_i x_i$.
The following table gives the neighbour sums, using the same column
order as the four equations above.
\[
\begin{array}{@{}ccccc@{}}
\toprule
t & R_{ij} & S_{ij} & K_j & C_{ij}\\ \midrule
0 & x_i & x_i & r\xi_v & 3\xi_v\\
1 & 0 & 0 & s & 2x_i\\
2 & g & 0 & 0 & 0\\
3 & 0 & 0 & rg & g\\
4 & g & g & 0 & 0\\
\bottomrule
\end{array}
\]
Testing each sum for equality to one yields the next row of the first
table, since $r\ge2$ and $g=\ind\{s=1\}$. In particular the duplicated
old bits cancel before $K_j$ computes the result.

\emph{Unary gates.}
For $x=x_1=g_v$, the history of either half is specified by the
following table. Each symbol is the common bit of the indicated
pair of distinct vertices.
\[
\begin{array}{@{}cccccc@{}}
\toprule
 t & (X_1,Y_1)&(X_2,Y_2)&(X_3,Y_3)&(X_4,Y_4)&(U,U')\\\midrule
0&0&0&0&0&\xi_v\\
1&x&0&0&0&0\\
2&0&x&0&0&0\\
3&0&0&x&0&0\\
4&0&0&0&x&0\\
5&0&0&0&0&x\\
\bottomrule
\end{array}
\]
With $X_0=W$ the non-transmitter equations are
\[
\begin{aligned}
Y_h'&=X_{h-1} &&(1\le h\le4),\\
X_h'&=\E(X_{h-1},X_{h+1},Y_{h+1}) &&(1\le h<4),\\
X_4'&=\E(X_3,U,U').
\end{aligned}
\]
At time zero $W=x$ and the two old output bits at $X_4$ cancel.
At time $t=h\in\{1,2,3,4\}$, the only potentially active internal
vertices are the pair $(X_h,Y_h)$, each with value $x$. The next pair, if internal, copies $X_h$. The preceding chain vertex,
if internal, sees two equal bits $x,x$ and a zero, and hence remains
inactive.
All other internal vertices read zero, and at time four $X_4$
is ready to transmit while the internal chain extinguishes on
the following step. Substitution in the equations gives exactly
the proposed internal history (the case of the incoming transmitter
$W$ is covered next).

\emph{The reciprocal edges.}
It remains to check the transmitters, which have so far only been
assigned proposed values. Write $I$ for a transmitter's unique
internal neighbour and $D_0,D_1$ for its downstream neighbours,
using two formal zeros if it is unused. In both ordinary gadgets
$I(t)=0$ for $0\le t\le3$, and $I(4)=g_v$.
A multi-input receiver offers either the pair
$(R_{i0},R_{i1})$ or $(S_{i0},S_{i1})$, and a unary receiver
offers $(X_1,Y_1)$. The tables show that every such pair is equal
at times zero through three and is $(0,0)$ at time four. Therefore
the proposed transmitter updates are
\[
\begin{aligned}
 W(t+1)&=\E(0,D_0(t),D_0(t))=0 &&(0\le t\le3),\\
 W(5)&=\E(g_v,0,0)=g_v .
\end{aligned}
\]
All local equations of every vertex, including all connections
between gadgets, have now been verified on the same proposed
configurations. By determinism these are the actual successive
configurations. Their endpoints are $\code(\xi)$ and $\code(P(\xi))$,
as required.
\end{proof}

By iteration, $Q^{5t}(\code(\xi))=\code(P^t(\xi))$ for every $t\ge0$.
We next recover the target dynamics at every physical step.

\section{Countdowns in physical time}\label{sec:physical-timer}

The data path accounts for the leading term of the countdown cost.
Implementing each copy separately would use twenty vertices per bit,
many of them leaves. We can share a single line among successive copies and
fill almost all missing incidences without obstructing the pulses.
For a subcubic graph $H$ we count missing incidences by its
\emph{total deficit}
\[
  \deficit(H)=\sum_{v\in V(H)}(3-\deg_H v)=3|V(H)|-2|E(H)|.
\]

\subsection{A line with bounded deficit}

\begin{lemma}[Physical line]\label{lem:line}
In a circuit as in Lemma~\ref{lem:five}, consider
a path $g_0\to g_1\to\cdots\to g_{\nu}\to g'$ with $\nu\ge1$.
Each $g_j$, $1\le j\le\nu$, is a unary copy with just one successor,
and $g'$ is unary. Keep the ordinary gadgets outside the string
$g_1,\ldots,g_{\nu}$. The string can be realized using
$\frac{40}{3}\nu+O(1)$ vertices with total deficit $O(1)$ on these
vertices. There is an injective, zero-preserving code $\code$ on the ordinary and
line vertices such that, starting from $\code(\xi)$ with all auxiliary
vertices zero, the restriction to these coded vertices at time $5r$
is $\code(P^r(\xi))$ for every $r\ge0$, where $P$ is the logical update.
\end{lemma}

\begin{proof}
\emph{Wiring and code.}
Take one transmitter $W$ from the pair reserved at $g_0$ for this
path and leave its mate unused. Put $X_0=W$ and $N=5\nu$.
For $1\le i\le N$ introduce $X_i,Y_i$ and edges
$X_{i-1}X_i,X_{i-1}Y_i$. Use $X_N,Y_N$ as the incoming transmitters
for the two halves of $g'$. Each then has two downstream neighbours.
Group the leaves $Y_i$ with $1\le i<N$ by $i\bmod 5$.
Within each class form disjoint triples, leaving at most two leaves
over. Give each triple two new auxiliary vertices $\alpha,\beta$,
each adjacent to all three leaves (Figure~\ref{fig:line}).
This graph is simple and subcubic.
The only deficient vertices on the line are the ungrouped leaves,
at most ten in all. Including the auxiliary vertices, the order contributed is
$2N+2(N-1)/3+O(1)=\frac{40}{3}\nu+O(1)$.

\begin{figure}[!htbp]
\centering
\begin{hostdiagram}
\begin{tikzpicture}[x=1cm,y=1cm,
  v/.style={circle,draw,minimum size=9mm,inner sep=1pt,font=\small},
  aux/.style={v,fill=black!12},ed/.style={semithick}]
\node[v] (x0) at (0,0) {$X_{i-1}$};
\node[v] (x1) at (1.95,0) {$X_i$};
\node[v] (x2) at (3.90,0) {$X_{i+1}$};
\node[v] (y1) at (1.95,-1.30) {$Y_i$};
\node[v] (y2) at (3.90,-1.30) {$Y_{i+1}$};
\draw[ed] (-.93,0)--(x0)--(x1)--(x2)--(4.83,0)
          (x0)--(y1) (x1)--(y2);
\draw[black!35] (5.45,.53)--(5.45,-1.92);
\node[aux] (a) at (6.70,-.65) {$\alpha$};
\node[aux] (b) at (10.47,-.65) {$\beta$};
\foreach \index/\y in {i/.47,j/-.65,h/-1.77}{
  \node[v] (Y\index) at (8.58,\y) {$Y_{\index}$};
  \draw[ed] (a)--(Y\index)--(b);
}
\node[font=\small] at (1.95,-2.62) {One step along the line};
\node[font=\small] at (8.58,-2.62) {A triple with $i\equiv j\equiv h\pmod5$};
\end{tikzpicture}
\end{hostdiagram}
\caption{Each $X_{i-1}$ feeds $X_i$ and $Y_i$. Two auxiliary vertices
complete the degrees of three leaves in the same phase. Their only
possible pulse occurs one tick after the leaves can be active.}
\label{fig:line}
\Description{On the left, each vertex of a path is joined to a leaf
indexed by its successor. On the right, two auxiliary vertices have
the same three leaves as neighbours. The path edges incident to these
leaves are omitted from the right panel.}
\end{figure}
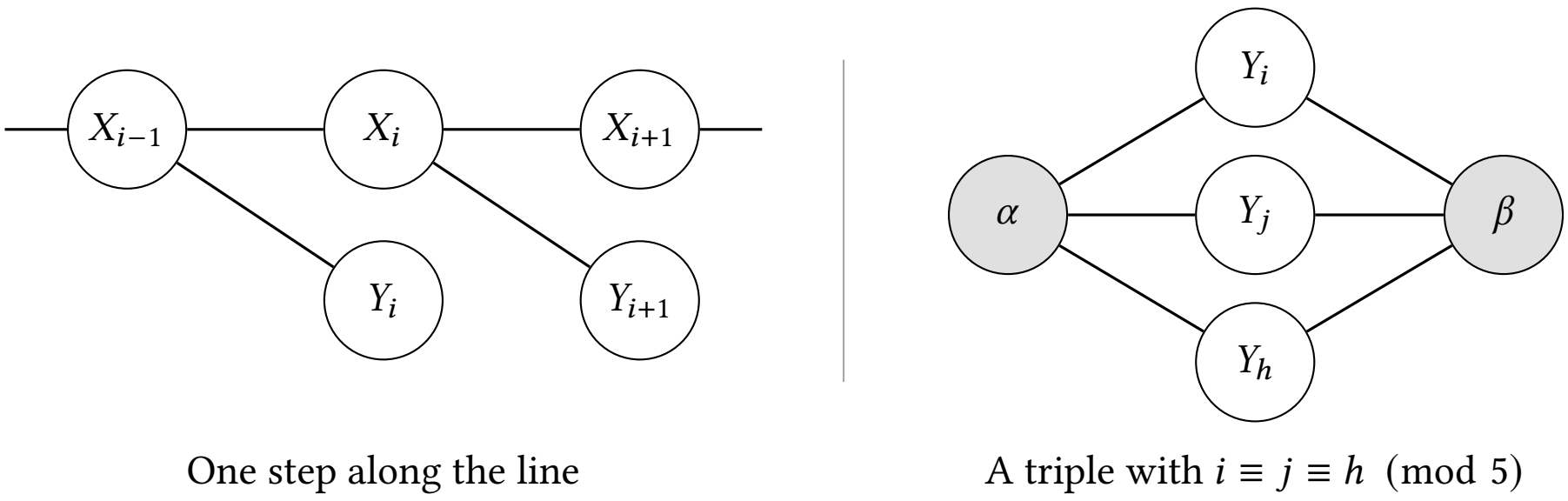

Use the ordinary code outside the line. Set $X_{5j}=Y_{5j}=\xi_{g_j}$
for $1\le j\le\nu$ and all other line bits to zero. This defines
$\code$ and makes injectivity immediate. Since the ordinary code
maps zero to zero, $\code(\zero)=\zero$.

\emph{Simultaneous induction.}
Prescribe on every ordinary gadget the five-step history of
Lemma~\ref{lem:five} in each block, with logical input $P^r(\xi)$ in
block $r$. On the line prescribe
\[
 X_i(t+1)=Y_i(t+1)=X_{i-1}(t),\qquad 1\le i\le N .
\]
Let each auxiliary pair follow its actual update from its three
leaves. These prescriptions agree with the initial state.
They imply $X_i(t)=Y_i(t)$, with possible activity only at
$t\equiv i\pmod5$, since $W$ is prescribed to be silent off phase zero.
Thus a pair $\alpha,\beta$ for residue $\kappa$ is equal and can
be active only at phase $\kappa+1$ modulo five.

We check the prescriptions at the same time on both sides of each
interface. For $i<N$, the two neighbours of $X_i$ beyond its predecessor
are the equal pair $X_{i+1},Y_{i+1}$. A grouped leaf $Y_i$ sees
$\alpha,\beta$ instead. In either case the pair can be active only at
phase $i+1$, while $X_{i-1}$ can be active only at phase $i-1$.
Hence Exactly-One copies $X_{i-1}$. An ungrouped leaf does so directly.
At $i=N$ the predecessor can be active only at phase four. Both
receiver pairs of the ordinary unary gadget $g'$ are equal and silent
at that phase, so the same update holds there.

Conversely, $X_1,Y_1$ are equal and silent at phase four, so the
transmitter $W$ follows its prescribed history. The shift on the
line gives, for $1\le j\le\nu$,
\[
     X_{5j}(5r+5)=X_{5(j-1)}(5r).
\]
Since $X_0(5r)$ carries the bit of $g_0$, induction on $r$ shows that
$X_N,Y_N$ supply the bit of $g_{\nu}$ at every block start and are silent
at all intermediate phases. These are precisely the inputs used in
the ordinary history of $g'$. All other ordinary equations are
unchanged. The prescribed histories therefore satisfy every local
update, proving the claim by determinism.
\end{proof}

If all coded vertices are zero, the auxiliary pairs become zero at
the next tick. At that tick their leaves stay zero because each pair
is equal. Thus the whole graph is then zero.

\subsection{From a transient to a countdown}

\begin{lemma}[Physical countdown]\label{lem:timer}
For every $M\ge1$ put $q=\lceil\log(M+1)\rceil$.
A simple subcubic graph $H_{\rm cnt}(M)$ of order
$\frac{40}{3}q+O(g(q))$ and deficit $O(g(q))$ realizes
$\mathcal D^{(M)}$ in single physical updates. The designated
configurations are a suffix of a trajectory of length at most
$2^q\,\mathrm{poly}(q)$ ending at $\zero$.
\end{lemma}
\begin{proof}
Use the Exactly-One version of Lemma~\ref{lem:serial}. The $\nu=\Ld-\aP-1$
copies on the data path lie between the output for $y$ and the
former data input, now a unary gate. Implement them by
Lemma~\ref{lem:line} and the remaining $O(g(q))$ gates by the
ordinary gadgets of Lemma~\ref{lem:five}. Since $\nu=q+O(g(q))$,
the stated order and deficit follow.

Initialize the coded vertices at $\code(\eta_q)$ and the auxiliary
pairs at zero. Let $\tau_q$ and $\widehat\tau_q$ be the first logical
and physical hitting times of zero. The coded restriction is nonzero
at $5(\tau_q-1)$ and zero at $5\tau_q$. Since zero is fixed, the
observation following Lemma~\ref{lem:line} gives
\[
           5(\tau_q-1)<\widehat\tau_q\le 5\tau_q+1 .
\]
In particular $\widehat\tau_q>M$. Apply
\eqref{eq:timer-countdown-states} to the physical trajectory.
Consecutive countdown values are represented by consecutive
physical configurations, including those between logical boundaries.

The designated configurations are the complete physical
configurations, including the auxiliary vertices, and not encodings
$\code(\cdot)$ of logical configurations. This distinction matters
because auxiliary pairs of residue $4$ may be nonzero at the block
boundaries $5r$, where Lemma~\ref{lem:line} controls only the coded
vertices. The embedding~\eqref{eq:timer-countdown-states} requires
only that the deterministic physical trajectory first reaches the
fixed configuration $\zero$ at time $\widehat\tau_q$.
\end{proof}

\section{Prescribed least periods in physical time}\label{sec:fast}

With the ordinary gadgets the two lap durations in
\eqref{eq:ordinary-round} would be $5(d+1)$ and $5(d+2)$.
The difference of five would force every return time constructed
from these laps to be divisible by five. We give the additional
copy layer $\bset$ a special implementation that takes a single
physical step on the configurations used by the clock.

\subsection{The exceptional copy gadget}

\begin{figure}[!htbp]
\centering
\begin{hostdiagram}
\begin{tikzpicture}[x=1.30cm,y=1.05cm,
  gv/.style={circle,draw,minimum size=9mm,inner sep=0pt,font=\small},
  tx/.style={gv,fill=black!13},
  ed/.style={semithick}]
  \node[gv] (i0) at (-1.35,.90) {$I_0$};
  \node[gv] (i1) at (-1.35,-1.30) {$I_1$};
  \node[tx] (w0) at (0,.90) {$W_0$};
  \node[tx] (w1) at (0,-1.30) {$W_1$};
  \node[tx] (u0) at (2.05,1.52) {$U_0$};
  \node[tx] (u1) at (2.05,.28) {$U_1$};
  \node[tx] (u2) at (2.05,-.76) {$U_2$};
  \node[tx] (u3) at (2.05,-1.84) {$U_3$};
  \node[gv] (r0) at (4.72,1.94) {$R_{20}$};
  \node[gv] (r1) at (4.72,1.10) {$R_{21}$};
  \node[gv] (s0) at (4.72,.24) {$S_{20}$};
  \node[gv] (s1) at (4.72,-.60) {$S_{21}$};
  \draw[ed] (i0)--(w0)--(u0);
  \draw[ed] (w0)--(u1);
  \draw[ed] (i1)--(w1)--(u2);
  \draw[ed] (w1)--(u3);
  \draw[ed] (u0)--(r0); \draw[ed] (u0)--(r1);
  \draw[ed] (u1)--(s0); \draw[ed] (u1)--(s1);
  \draw[densely dashed,gray] (.93,-2.25)--(.93,2.4);
  \draw[densely dashed,gray] (3.3,-2.25)--(3.3,2.4);
  \node[font=\small,align=center] at (-.3,-2.65)
     {Source gadget\\$L_i$};
  \node[font=\small,align=center] at (2.05,-2.65)
     {Special copy\\$B_i$};
  \node[font=\small,align=center] at (4.72,-2.65)
     {Ordinary register\\gadget $v_i$};
\end{tikzpicture}
\end{hostdiagram}
\caption{Physical interface of the special copy gate. Its only private
vertices are $U_0,\ldots,U_3$. The source gadget is shown on the left,
and the receivers of the ordinary register gadget on the right.
Solid lines show undirected edges. Dashed lines delimit the gadgets.}
\label{fig:fast-copy-gadget}
\Description{Two source transmitters W0 and W1 each feed two new U vertices. The first two U vertices connect to the pairs of R and S receivers of the register. The last two are leaves.}
\end{figure}
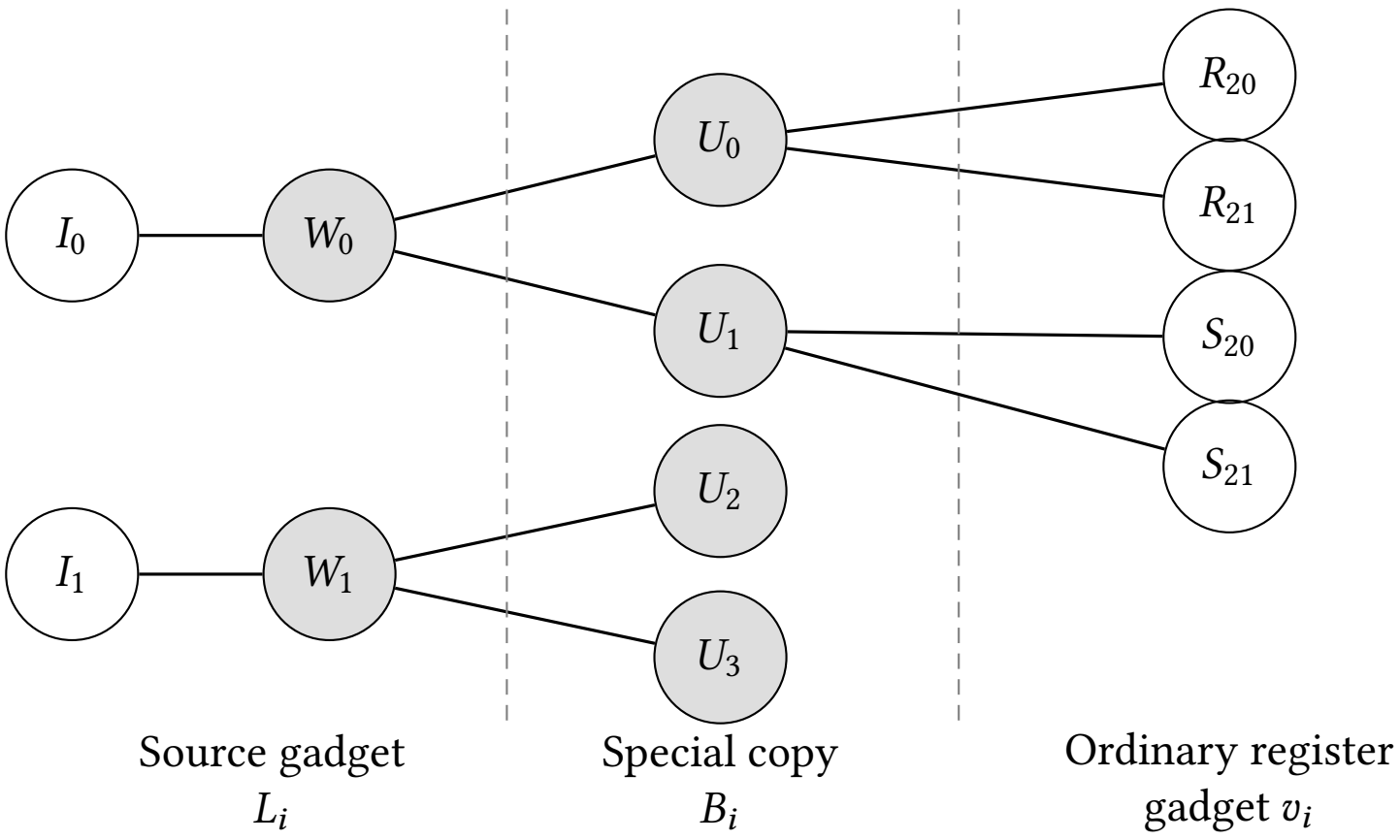

For a word position $i$, take a reserved transmitter pair $W_0,W_1$
of the ordinary long-output gate $L_i$, one from each half.
Introduce four new vertices $U_0,\ldots,U_3$, all transmitters of
the special copy. Add the edges
\begin{equation}\label{eq:fast-copy-edges}
                  W_0U_0,\quad W_0U_1,\quad W_1U_2,\quad W_1U_3 .
\end{equation}
Use $U_0,U_1$ as the incoming pair at the binary register gate
$v_i$, with $S_i^{\rm out}$ as its other input. Thus, numbering the special
input as input~2, $U_0$ is joined to $R_{20},R_{21}$ of that gate,
and $U_1$ is joined to $S_{20},S_{21}$. Leave $U_2,U_3$
unused. The four new vertices have degrees $3,3,1,1$ after these
connections. Each source transmitter has exactly two new neighbours,
as with an ordinary gate. Figure~\ref{fig:fast-copy-gadget} shows the
complete interface. The code $\code$ is extended by representing
the bit of $B_i$ as
\begin{equation}\label{eq:fast-copy-code}
                    U_0=U_1=U_2=U_3=\xi_{B_i}.
\end{equation}

For reference, the local update equations on this interface are
\begin{equation}\label{eq:fast-copy-local}
\begin{aligned}
 U_0'&=\E(W_0,R_{20},R_{21}), & U_1'&=\E(W_0,S_{20},S_{21}),\\
 U_2'&=W_1, & U_3'&=W_1,\\
 W_0'&=\E(I_0,U_0,U_1), & W_1'&=\E(I_1,U_2,U_3),
\end{aligned}
\end{equation}
where $I_0,I_1$ are the internal neighbours of $W_0,W_1$ in the
ordinary source gadget. These equations make clear why an isolated
active long word matters. If $W_0=1$ and the encoded register bit
is also one, $U_0$ sees three ones and would not copy $W_0$.

\subsection{Compatibility with the ordinary gates}

Let $P$ denote the logical map of the closed clock circuit,
including $B_i$ as unary gates, and let $Q=F_{H_{\rm clock}}$ denote the physical
update of the modified clock graph. A word $\xi$ is supported on a set
of gates if it is zero at all other gates.

\begin{lemma}[Two types of boundaries]\label{lem:extra}
For every logical configuration $\xi\in\bit^W$ of the modified clock, the following hold.
\begin{enumerate}
\item If $\xi$ is zero on $\lset$, then
      \begin{equation}\label{eq:fast-ordinary-boundary}
                   Q^5(\code(\xi))=\code(P(\xi)),
      \end{equation}
      and at the four intermediate times all transmitters are zero.
\item If $\xi$ is supported on the long outputs $\lset$, then
      \begin{equation}\label{eq:fast-exceptional-boundary}
                   Q(\code(\xi))=\code(P(\xi)).
      \end{equation}
      The logical configuration $P(\xi)$ is supported on the special
      copies $\bset$, and its $i$-th copy bit equals $\xi_{L_i}$.
\end{enumerate}
\end{lemma}

\begin{proof}
\emph{Case 1.} Suppose all long-output bits are zero.
For every ordinary gate prescribe the same five-step history
as in Lemma~\ref{lem:five}, with old bits $\xi$ and new bits $g=P(\xi)$.
For each special copy prescribe all four transmitters equal to
$\xi_{B_i}$ at time zero and zero at times $1,\ldots,5$.
This agrees with its desired new bit $g_{B_i}=\xi_{L_i}=0$.
Every input to an ordinary gate in the prescribed history
is therefore its old bit at time zero and zero at times one
through four, irrespective of the type of its predecessor.
All non-transmitter equations in the proof of Lemma~\ref{lem:five}
are unchanged. Similarly, ordinary transmitters that do not feed a
special copy meet the same downstream-pair conditions as before.

Consider now the six equations \eqref{eq:fast-copy-local}.
At times $0,\ldots,4$, $W_0=W_1=0$ in the proposed trajectory,
by the assumption on $\xi$ and the ordinary transmitter table.
The two pairs of register receivers $(R_{20},R_{21})$ and
$(S_{20},S_{21})$ have equal entries at each such time.
Hence $U_0'=\E(0,z,z)=0$ and likewise $U_1'=0$, while
$U_2'=U_3'=0$ since $W_1=0$. All four proposed special
transmitter histories are correct. Conversely, the downstream
pair of each $W_j$ consists of two equal special transmitters at
all five update times, and both are zero at time four.
The internal neighbour $I_j$ is zero through time three and carries
$g_{L_i}$ at time four. Therefore $W_j$ has the required ordinary
history, including the possibly nonzero value $g_{L_i}$ at
time five. This does not require the new long-output bits to vanish.
These checks include all altered equations at the interfaces.
Thus the proposed trajectory satisfies every local update and
has the asserted endpoints and intermediate transmitter values.

\emph{Case 2.} Suppose the logical configuration is supported on $\lset$.
Only the special copies have potentially nonzero logical inputs,
because each $L_i$ feeds just its own copy. In particular every
ordinary gate has all its input transmitters zero at the encoded
boundary. For an ordinary multi-input gate with old bit $\xi_v$,
the neighbour sums at $R_{ij},S_{ij},K_j,C_{ij}$ at this boundary
are respectively $0,0,r\xi_v,3\xi_v$, as in the multi-input table
of Lemma~\ref{lem:five}. None equals one. In an ordinary unary
gate the chain and leaves also receive only zeros, except that
$X_4$ sees two equal old output bits, giving a sum of $2\xi_v$.
Consequently all ordinary non-transmitters vanish after one
physical update.
Every ordinary transmitter has an internal neighbour equal to
zero at the boundary. Its downstream neighbours agree.
Ordinary receivers are equal by their encoding, and the special
copies are initially zero. Thus every ordinary transmitter also
becomes zero. Finally, the register is initially zero, and $W_0=W_1$
equals the old bit $\xi_{L_i}$ for each input pair. By
\eqref{eq:fast-copy-local}, all four special transmitters become
$\xi_{L_i}$. This is precisely the code of the logical configuration
$P(\xi)$, supported on $\bset$. The argument checks the whole graph
in a single physical update.
\end{proof}

\subsection{Physical duration of a lap}\label{sec:periods}

Start at $\code(\widehat{\rw})$ for a valid word $\rw$.
During the first $d$ logical advances each starting boundary is zero
on $\lset$. Lemma~\ref{lem:extra}(1) therefore takes the word to
the split in $5d$ physical steps. If $e=0$, a further five steps
return the short word to the register. If $e=1$, the split is
supported on $\lset$. Part~(2) transfers the word to $\bset$ in
one step, after which part~(1) restores the register in five steps.
Thus, with $D=5(d+1)$,
\begin{equation}\label{eq:fast-lap}
   Q^{D+e}(\code(\widehat{\rw}))=\code(\widehat{\yw}).
\end{equation}
To verify minimality, choose any transmitter $u_*$ of the marker
gate in the register. At intermediate encoded boundaries only a
nonregister layer can be active. All transmitters vanish inside
an ordinary advance, and the exceptional advance has no intermediate
step. Therefore
\begin{equation}\label{eq:marker-silence}
 (Q^t(\code(\widehat{\rw})))_{u_*}=\ind\{t=0\text{ or }t=D+e\}
               \qquad(0\le t\le D+e).
\end{equation}
Lemma~\ref{lem:long} now applies in physical time. The same simple
subcubic graph $H_{\rm clock}$ realizes every least period from
$D^2$ to $m$. Its order is $O(k\log(k+1))$ by
\eqref{eq:clock-layout-bounds}, since each ordinary gate and each
special copy use only a constant number of vertices.

\subsection{Completing the period range}

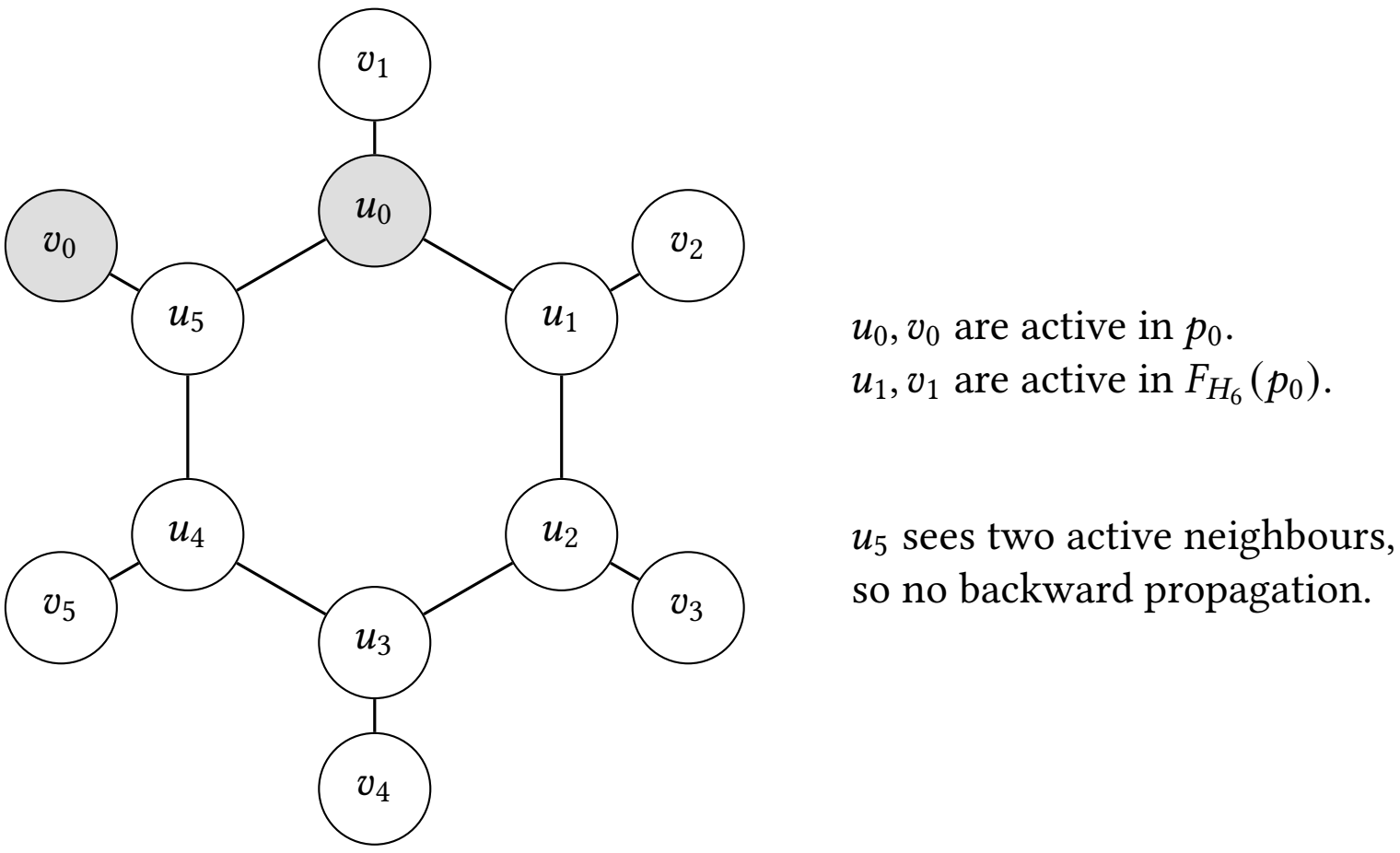
\begin{figure}[!htbp]
\centering
\begin{hostdiagram}
\begin{tikzpicture}[v/.style={circle,draw,minimum size=8mm,inner sep=0pt,font=\small},
  active/.style={v,fill=black!13},ed/.style={semithick}]
  \foreach \i in {0,...,5}{
    \pgfmathsetmacro{\ang}{90-60*\i}
    \ifnum\i=0
      \node[active] (u\i) at (\ang:1.55) {$u_{\i}$};
    \else
      \node[v] (u\i) at (\ang:1.55) {$u_{\i}$};
    \fi
    \pgfmathtruncatemacro{\nxt}{mod(\i+1,6)}
    \ifnum\nxt=0
      \node[active] (v\nxt) at (\ang:2.6) {$v_{\nxt}$};
    \else
      \node[v] (v\nxt) at (\ang:2.6) {$v_{\nxt}$};
    \fi
    \draw[ed] (u\i)--(v\nxt);
  }
  \foreach \i in {0,...,5}{
    \pgfmathtruncatemacro{\nxt}{mod(\i+1,6)}
    \draw[ed] (u\i)--(u\nxt);
  }
  \node[anchor=west,align=left,font=\small] at (3.3,.5)
    {$u_0,v_0$ are active in $p_0$.\\
     $u_1,v_1$ are active in $F_{H_6}(p_0)$.};
  \node[anchor=west,align=left,font=\small] at (3.3,-1.0)
    {$u_5$ sees two active neighbours,\\ so no backward propagation.};
\end{tikzpicture}
\end{hostdiagram}
\caption{The short-period graph for $\ell=6$. The shaded vertices
are active at one time, and the offset of the leaves forces clockwise
travel after the next update.}
\label{fig:period-short}
\Description{A six-cycle of inner u vertices with one exterior v leaf at each inner vertex, offset by one index. Vertices u0 and v0 are shaded. The next active pair has index one.}
\end{figure}

\begin{lemma}[Short periods]\label{lem:short-period}
For each $\ell\ge3$ there is a connected simple subcubic graph
$H_\ell$ of order $2\ell$ whose Exactly-One update contains a
cycle of least period $\ell$.
\end{lemma}
\begin{proof}
We use a cyclic variant of the directional wire of
Goles et al.~\cite[Proposition~3 and Figure~12 of the arXiv version]{GAMRW2021}.
Take vertices $u_i,v_i$ for $i\in\Z/\ell\Z$ and add edges
\begin{equation}\label{eq:period-short-edges}
                   u_i u_{i+1},\qquad u_i v_{i+1}.
\end{equation}
Thus the $u_i$ form a cycle, and $v_i$ is a leaf attached to
$u_{i-1}$, not to $u_i$. Let $p_i$ have exactly the pair $u_i,v_i$
active. In $p_i$ the neighbour sums at vertices $u_j,v_j$ are
respectively
\[
       \ind\{j=i+1\}+2\ind\{j=i-1\},
        \qquad \ind\{j=i+1\},
\]
with indices taken modulo $\ell$. The indices $i-1$ and $i+1$
are distinct since $\ell\ge3$. The next active pair is therefore
$u_{i+1},v_{i+1}$. In particular the backward pulse is suppressed
by two active neighbours at $u_{i-1}$.
As illustrated in Figure~\ref{fig:period-short}, this produces a travelling
pair of active vertices. The configurations $p_0,\ldots,p_{\ell-1}$
are distinct, giving the asserted least period.
\end{proof}

A single edge $H_2$ has update $(x,y)\mapsto(y,x)$, so it
provides a two-cycle as well as two fixed configurations.
Period one is also available as the zero configuration on
every module.

\begin{corollary}[Complete clock factor]\label{cor:clock}
There is a simple subcubic graph $H_{\rm per}$ of order $O(k\log(k+1))$ whose Exactly-One map contains an orbit of every
least period $1,\ldots,m$.
\end{corollary}
\begin{proof}
Let $H_{\rm clock}$ be the programmable clock graph, and take
the disjoint union
\begin{equation}\label{eq:period-all-modules}
 H_{\rm per}=H_{\rm clock}\sqcup H_2
            \sqcup\bigsqcup_{\ell=3}^{\min(m,D^2-1)}H_\ell.
\end{equation}
We may include $H_{\rm clock}$ even when $m<D^2$, in which
case no required orbit uses it. For each desired least period,
choose the corresponding initial state in one module, leaving
all the others at zero. Period one uses the all-zero configuration.
Because all zero configurations are fixed, the resulting orbit
has the same least period in the union. The long module costs
$O(k\log(k+1))$ vertices, and the short ones at most
$\sum_{\ell=2}^{D^2-1}2\ell=O(D^4)$. Hence the total is
\[
     O(k\log(k+1)+D^4)=O(k\log(k+1)),
\]
using $D=O(\log(k+1))$.
\end{proof}

For the physical realization of $\Clk$,
choose once and for all an initial configuration
$z_{\ell,0}\in\bit^{V(H_{\rm per})}$ of least period $\ell$
for each $1\le\ell\le m$, and let
$z_{\ell,a}=F_{H_{\rm per}}^a(z_{\ell,0})$ for $a\in[\ell-1]_0$.
In particular $z_{1,0}=\zero$. Distinct phases on a least-period-$\ell$
orbit are distinct configurations. Different periods also give
disjoint orbits. The map $(\ell,a)\mapsto z_{\ell,a}$ from the clock state space to these
configurations is an exact embedding. In particular, the phase
is a physical time $a$, not the lap counter $j$ in the programmable
clock.

\section{Assembly of the common cubic host}\label{sec:finish}

\subsection{Connecting the modules and completing the degrees}\label{sec:complete}

The line of Lemma~\ref{lem:line} has bounded deficit regardless of its
length. To retain this saving we charge the completion only for the
missing incidences.

\begin{lemma}[Completion by missing incidences]\label{lem:cheap-completion}\label{lem:completion}
Let $H$ be a finite simple subcubic graph with $\deficit(H)\ge1$ in which
every connected component has a vertex of degree less than three. Then
there are a simple connected cubic graph $G$ with
$|V(G)|\le|V(H)|+2\deficit(H)+7$ and an injection
$\iota:\bit^{V(H)}\to\bit^{V(G)}$ with $F_G\circ\iota=\iota\circ F_H$ on all of
$\bit^{V(H)}$.
\end{lemma}

\begin{proof}
If $\deficit(H)$ is odd, add an isolated vertex $o$. Let $D'$ be the
resulting deficit, so $D'\ge2$ is even and $D'\le\deficit(H)+3$. For each missing
incidence add a vertex
$z_i$ adjacent to the corresponding deficient vertex, $1\le i\le D'$. Add
vertices $p_1,\ldots,p_{D'}$, the edges of the cycle
$z_1p_1z_2p_2\cdots z_{D'}p_{D'}z_1$, and the matching
$\{p_{2i-1}p_{2i}:1\le i\le D'/2\}$. Every vertex now has degree three. The graph is simple even for $D'=2$, when the cycle has four vertices. It is connected because every
component contains a deficient vertex and all $z_i$ lie on one cycle. Let
$\iota(x)$ equal $x$ on $V(H)$, zero on every $z_i$ and on $o$ if present, and one on
every $p_i$. A vertex of $H$ sees its old neighbours and zeros, so its
update is unchanged. Each $z_i$ sees at least two ones and is updated to zero.
Each $p_i$ sees $0,0,1$ and is updated to one. The optional vertex $o$
sees three zeros. This proves the claimed identity, and we added at most
$2D'+1\le 2\deficit(H)+7$ vertices.
\end{proof}

\subsection{Size and exactness}

\begin{theorem}[Explicit upper bound]\label{th:explicit-upper}
There is a common connected cubic Exactly-One host of order
\[
           \frac{20}{3}\,b^2+O\bigl(b\,g(b)\bigr).
\]
\end{theorem}

\begin{proof}
Use the product of Lemma~\ref{lem:path-code}. Encode each fixed bit
$x$ by $(x,x)$ on an isolated edge. For each countdown take its
physical realization in Lemma~\ref{lem:timer}. Use the clock of
Corollary~\ref{cor:clock}. The resulting subcubic graph is
\begin{equation}\label{eq:core}
 H_m =
 \underbrace{K_2\sqcup\cdots\sqcup K_2}_{k\ \text{edges}}
 \ \sqcup\ H_{\rm cnt}(m-1)\
 \sqcup\bigsqcup_{j=0}^{k-1}H_{\rm cnt}(M_j)\
 \sqcup\ H_{\rm per},
\end{equation}
where $K_2$ denotes a single edge and all copies are disjoint
(Figure~\ref{fig:assembly-factors}).

\begin{figure}[!htbp]
\centering
\begin{hostdiagram}
\begin{tikzpicture}[every node/.style={font=\small},
  box/.style={draw,rounded corners=2pt,align=center,minimum height=10mm,
              minimum width=34mm,inner sep=4pt},ar/.style={->,semithick}]
\node[box] (fixed) at (-4.2,0) {Component identifier\\$k$ fixed bits};
\node[box] (cnt) at (0,0) {Depth and ranks\\$1+k$ countdowns};
\node[box] (per) at (4.2,0) {Cycle and phase\\one clock for $1\le\ell\le m$};
\node[box] (union) at (0,-1.55) {Disjoint union $H_m$};
\node[box,fill=black!8] (cub) at (0,-3.15) {Connected cubic graph $G_m$};
\draw[ar] (fixed.south)--(-4.2,-1.55)--(union.west);
\draw[ar] (per.south)--(4.2,-1.55)--(union.east);
\draw[ar] (cnt)--(union);
\draw[ar] (union)--node[right=5pt]{completion with $O(k\,g(k))$ new vertices}(cub);
\end{tikzpicture}
\end{hostdiagram}
\caption{The three parts of the code run in parallel. Only the
countdowns contribute to the leading term in the order of $G_m$.}
\label{fig:assembly-factors}
\Description{The fixed bits, the depth and branch countdowns, and the
clock form disjoint modules. Their union is completed to a connected
cubic graph by filling the degree deficits.}
\end{figure}
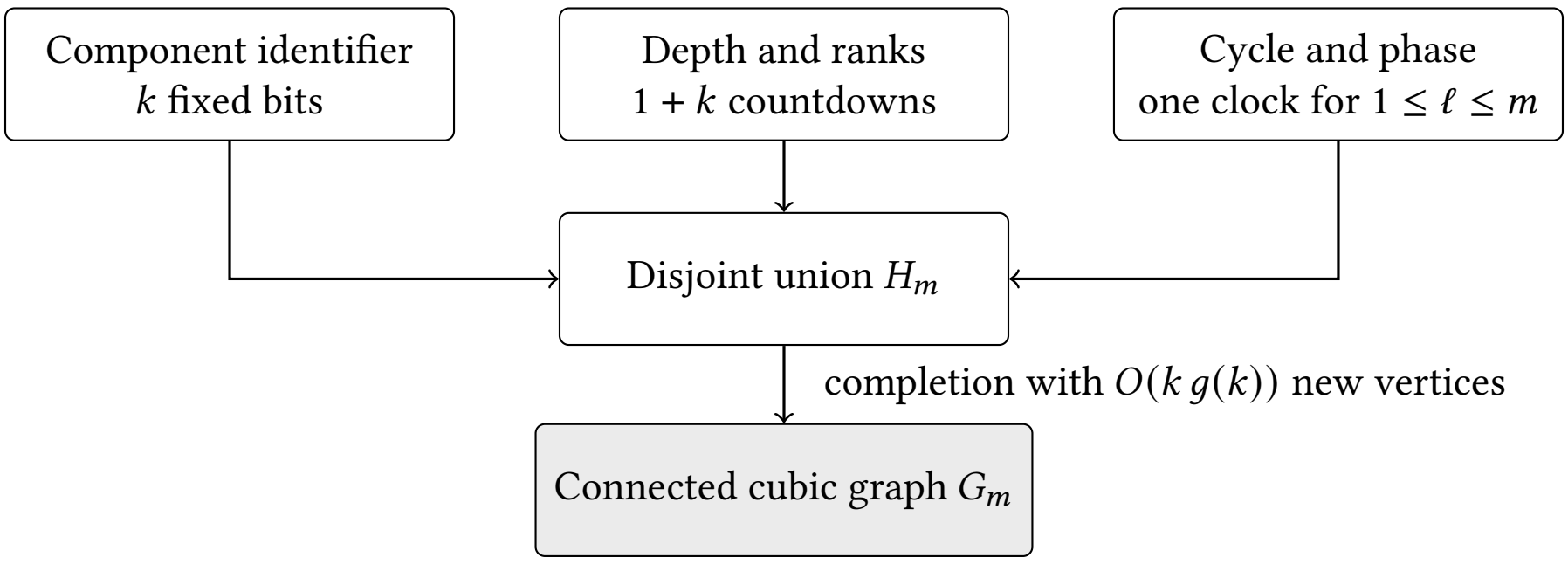

Every component has a deficient vertex. Each multi-input half
contains degree-two receivers $S_{ij}$. A unary half contains leaves
on its chain, and its first leaf $Y_1$ is joined to the chain
through the incoming transmitter. Every line and every special
copy meets an ordinary gadget. The fixed edges and the short-period
graphs have leaves. Thus Lemma~\ref{lem:cheap-completion} supplies
a connected cubic graph $G_m$ and an embedding $\iota$ of the whole
dynamics on $H_m$.

Let $U_m$ be the update of $\mathcal W_m$ and let $\jmath$ be the
product of the factor encodings. For any target $(X,T)$ from the
specified class, $\varphi_T=\iota\circ\jmath\circ\psi_T$ is injective
and
\[
 F_{G_m}\circ\varphi_T
 =\iota\circ F_{H_m}\circ\jmath\circ\psi_T
 =\iota\circ\jmath\circ U_m\circ\psi_T
 =\varphi_T\circ T .
\]
This is a one-step identity on the physical graph. Both $\jmath$
and $\iota$ can be fixed before the target is given.

The depth countdown has width $k$ and the branch widths are $k-j$
by Remark~\ref{rem:path-widths}. The clock has order
$O(k\log(k+1))$, so Lemma~\ref{lem:timer} gives
$\deficit(H_m)=O(k\,g(k))$. The cost of the completion is of this
same order. Consequently
\begin{equation}\label{eq:total-size}
 |V(G_m)|=\frac{40}{3}\left(k+\sum_{j=0}^{k-1}(k-j)\right)
             +O(k\,g(k))
         =\frac{20}{3}b^2+O(b\,g(b)).
\end{equation}
\end{proof}

\begin{proof}[Proof of Theorem~\ref{th:algorithm}]
We count bit operations with random access to tables using
$O(k)$-bit addresses, charging for arithmetic on the addresses.
The layouts, the grouping of leaves, and the cubic completion are
deterministic constructions of size and running time polynomial in $k$.
The graph construction does not traverse any of the exponentially
long trajectories. We need these only to tabulate an embedding.

Given the successor table, compute the abstract codes by the traversal
following Remark~\ref{rem:path-widths}. For each countdown simulate
to extinction and retain the suffix in \eqref{eq:timer-countdown-states}.
A step costs $\mathrm{poly}(k)$ bit operations. By Lemma~\ref{lem:timer}
the total number of steps is at most a polynomial in $k$ times
\[
                2^k+\sum_{j=0}^{k-1}2^{k-j}<3\cdot2^k=O(m).
\]
Generate only the clock orbits for the distinct cycle lengths of
the target. Their lengths sum to at most $|X|$, and their starting
states are explicit in Section~\ref{sec:periods}. Look up the
factor states and apply $\iota$ once for each target state. This
takes $O(m\,\mathrm{polylog}\,m)$ bit operations overall, including
the $O(|X|k^2)$ output bits.
\end{proof}

\subsection{Degree optimality}

\begin{proposition}\label{prop:degree}
No finite connected simple graph of maximum degree at most two
under Exactly-One admits an exact embedding of the identity
on five states.
\end{proposition}
\begin{proof}
A connected graph of maximum degree at most two is a singleton,
a path or a cycle. On every degree-two vertex in the path or
cycle the fixed-point equation is
$x_i=x_{i-1}\oplus x_{i+1}$, or equivalently
$x_{i+1}=x_i\oplus x_{i-1}$. Thus the first two bits determine
all subsequent bits. Endpoint or closure equations can only
reduce the number of possibilities, so there are at most four
fixed configurations. A singleton has only one. An embedding
of the five-state identity would require five distinct fixed
configurations.
\end{proof}

\subsection{Comparison with a parallel countdown}
\label{ssec:parallel}

The following alternative shows that the long serial line
is not necessary to achieve $O((\log m)^2)$ vertices.
It uses only ordinary gadgets, although the resulting
upper bound does not provide an explicit leading constant.

\begin{remark}[Parallel implementation]\label{rem:parallel}
A width-$q$ countdown can also be implemented using ordinary
gadgets, with at most $\lambda q+\mu$ physical vertices for
absolute constants $\lambda,\mu$, and with extinction time
$\Theta(2^q)$.
With these modules the construction gives
\[
    n_\E(m)\le\frac32\lambda b^2+O(b\log b).
\]
\end{remark}

\begin{proof}
Use data bits $\beta_i$ and enable bits $a_i$ for
$0\le i<q$, and carry bits $c_i$ for $1\le i\le q$,
writing $c_0=a_0$.
Initialize all enables to one and all remaining bits
to zero. In one register round compute
\begin{equation}\label{eq:timer}
\begin{aligned}
 \beta_i'&=a_i\land(\beta_i\oplus c_i),&
 c_{i+1}'&=\beta_i\land c_i &&(0\le i<q),\\
 a_0'&=a_0\land\neg c_q,&
 a_{i+1}'&=a_i &&(0\le i<q-1).
\end{aligned}
\end{equation}

\emph{Carry propagation.}
Consider first the auxiliary evolution in which all
enables are held at one.
For $1\le i\le q$, the successive pulses of $c_i$
occur at rounds
\[
    t_{i,\ell}=\ell 2^i+i-1,
    \qquad \ell=1,2,\ldots.
\]
We prove this by induction on $i$.
Since $c_0=1$, the bit $\beta_0$ alternates between
zero and one, and $c_1$ pulses at rounds
$2,4,6,\ldots$.

Now suppose the formula holds for some $i<q$.
The bit $\beta_i$, initially zero, toggles one round
after each pulse of $c_i$.
Since consecutive pulses of $c_i$ are $2^i\ge2$
rounds apart, $\beta_i$ equals one at precisely the
even-numbered pulses of $c_i$.
Hence $c_{i+1}'=\beta_i\land c_i$ produces an outgoing
pulse one round after each of these, giving
\[
    t_{i+1,\ell}
    =t_{i,2\ell}+1
    =\ell 2^{i+1}+i.
\]
This completes the induction.

\emph{Extinction.}
The actual register agrees with the auxiliary evolution
up to and including the first overflow, which occurs at
round
\[
    r_*=2^q+q-1.
\]
At round $r_*+1$, the enable $a_0$ becomes zero and
remains zero thereafter.
By the equations for the enables, all $a_i$ vanish
by round $r_*+q$.
All data bits then vanish within one further round,
and all carry bits within another round.
The all-zero word is fixed by~\eqref{eq:timer}.

Let $\tau_q$ be the first round at which the register
reaches the all-zero word.
Since the register is nonzero at round $r_*$, we obtain
\[
    2^q+q\le\tau_q\le 2^q+2q+1.
\]
In particular,
\[
    \tau_q=2^q+O(q).
\]

\emph{Physical implementation.}
The layout in Section~\ref{ssec:layout} has constant
depth in this case: each output is computed by a
constant-size Boolean circuit, and each input bit has
bounded use.
All the coordinate functions in~\eqref{eq:timer}
preserve zero.
Return every output directly to its input, now a unary
gate.
The resulting layered circuit has $O(q)$ gates.
Let $\delta$ be the duration of a register round in
logical ticks, an absolute constant independent of $q$.
By zero preservation, only one layer can carry a
nonzero word at a time.

Let $P$ denote the logical update map, let $Q=F_H$
be the physical update map, and let $\xi_0$ be the
initial logical configuration.
Lemma~\ref{lem:five} gives
\[
    Q^{5s}(\code(\xi_0))
    =\code(P^s(\xi_0))
    \qquad(s\ge0).
\]
In particular, one register round corresponds to
$5\delta$ physical updates.
Since $\code(\zero)=\zero$, the physical trajectory
reaches the all-zero configuration by time
$5\delta\tau_q$.
Moreover, it is nonzero at time $5\delta r_*$,
by injectivity of $\code$.
Thus its first extinction time $\widehat{\tau}_q$
satisfies
\[
    5\delta r_*<\widehat{\tau}_q
    \le5\delta\tau_q,
\]
and hence $\widehat{\tau}_q=\Theta(2^q)$.

All configurations preceding the first visit to the
all-zero configuration are distinct, since a repetition
would force the subsequent trajectory to be periodic.
As
\[
    \widehat{\tau}_q>5\delta r_*\ge2^q,
\]
the construction in~\eqref{eq:timer-countdown-states}
realizes a countdown of any capacity $M\le2^q-1$
using consecutive physical configurations.
In particular, no time rescaling is introduced.

The number of physical vertices is at most
$\lambda q+\mu$ for suitable absolute constants
$\lambda,\mu$.

\emph{Completion and total size.}
For the deficit, charge each edge between gadgets to
its receiving gate.
A unary gate accounts for $20$ vertices and
$16+4=20$ edges.
An arity-$r$ gate, for $r=2,3$, accounts for $8r+2$
vertices and $8r+4r=12r$ edges.
Their respective contributions to $3|V|-2|E|$ are
\[
    3\cdot20-2\cdot20=20
\]
and
\[
    3(8r+2)-2(12r)=6.
\]
Thus the total deficit is at most the order of the
graph, even if some transmitters are unused.

Furthermore, every connected component contains an
ordinary gadget and hence a vertex whose degree remains
less than three after the inter-gadget connections.
The hypotheses of Lemma~\ref{lem:cheap-completion}
are therefore satisfied for the countdown modules.

By that lemma, the countdowns contribute at most three
times their total order to the completed graph, up to
the additive $O(k\log(k+1))$ cost of the remaining
factors and their completion.
Summing the widths in~\eqref{eq:total-size} gives
\[
\begin{aligned}
 n_\E(m)
 &\le
 3\lambda\left(k+\sum_{j=0}^{k-1}(k-j)\right)
 +O(k\log(k+1))\\
 &=\frac32\lambda b^2+O(b\log b).
\end{aligned}
\]
\end{proof}

The upper bound in Theorem~\ref{th:main} is now established. For
the lower bound, we turn to a constraint on all such graphs,
independent of how they are constructed.

\section{Entropy bounds for local decoders}\label{sec:price}

A universal host must retain many distinguishable states after any
fixed number of steps, by Lemma~\ref{lem:long-image}. To exploit
this constraint we put a probability distribution on initial states
for which the entropy stays constant over the entire time interval.
Local restrictions will then impose an upper bound on this entropy.

Let $F:\bit^n\to\bit^n$ and let $\tau\ge1$ denote a time horizon
throughout this section. Choose one
preimage under $F^\tau$ of each element of $F^\tau(\bit^n)$, take $X_0$
uniform on these representatives, and set $X_t=F^t(X_0)$. Write
$H$ for entropy in bits and $\wt(x)$ for Hamming weight. Then
\begin{equation}\label{eq:constant-entropy}
 H(X_t)=H_*:=\log|F^\tau(\bit^n)|\qquad (0\le t\le \tau).
\end{equation}
Indeed, $X_\tau$ is uniform on the image and $H(X_\tau)\le H(X_t)\le H(X_0)$,
with equality at the two ends. We use two standard entropy inequalities.

\begin{itemize}
\item \emph{Gibbs.} If $Y$ is a random variable on a finite set
      $\mathcal Y$ and $W:\mathcal Y\to(0,\infty)$, then
      $H(Y)+\mathbb E\log W(Y)\le\log\sum_{y\in\mathcal Y}W(y)$.
\item \emph{Shearer~\cite{CGFS1986}.} If every $v\in V$ lies in at least
      $\kappa$ members of an indexed family $\mathcal S$ of subsets of $V$, counted with multiplicity, then
      $\sum_{S\in\mathcal S}H(X|_S)\ge\kappa H(X)$ for every random
      $X\in\bit^V$.
\end{itemize}

\subsection{Sparsity at locality two}

Almost all outputs of the construction in Theorem~\ref{th:binary}
are copies. We show that bounded fan-out forces almost all outputs
of any decoder attaining the same leading constant to be affine.

\begin{proposition}[Sparsity of nonaffine outputs]\label{prop:sparsity}
Let $D:\bit^n\to\bit^n$ have locality two and fan-out at most $\Delta$, and
let $N$ be the number of outputs that are not affine functions of their
inputs. Then
\[
  (\Delta+1)\bigl(n-\log|D(\bit^n)|\bigr)\ge
  N\bigl(3-2\log(1+\sqrt3)\bigr),\qquad 3-2\log(1+\sqrt3)>0.1 .
\]
Consequently, if $D$ is $m$-universal with $n=(\frac12+o(1))b^2$ and
$\Delta$ is bounded, then $N=o(b^2)$.
\end{proposition}

\begin{proof}
Use \eqref{eq:constant-entropy} with $F=D$, $\tau=1$ and $X=X_0$,
so $H(X)=H(D(X))=\log|D(\bit^n)|$.

Let $Y_i=D(X)_i$. A nonaffine output has $|J_i|=2$. A two-bit
truth table of even weight is constant, a literal, or a parity
function up to complementation. Thus a nonaffine output has one
singleton class and one class of size three. If
$\rho$ is the probability of the singleton class, then $H(Y_i)=h(\rho)$ and
$H(X|_{J_i})\le h(\rho)+(1-\rho)\log3$, where $h$ is the binary entropy. Maximizing
$2h(\rho)+(1-\rho)\log3$ at $\rho=1/(1+\sqrt3)$ gives
$H(X|_{J_i})+H(Y_i)\le2\log(1+\sqrt3)$ for every nonaffine output.
The bound $3-2\log(1+\sqrt3)>0.1$ is equivalent to
$(1+\sqrt3)^{20}<2^{29}$. Writing $(1+\sqrt3)^{20}=\alpha+\beta\sqrt3$
with integers $\alpha,\beta$, this reduces to the integer inequality
$3\beta^2<(2^{29}-\alpha)^2$ with $\alpha<2^{29}$.

If $\Delta=0$, then $N=0$ and the claim is immediate.
Otherwise each input lies in at most $\Delta$ sets $J_i$. Add singletons $\{j\}$ so
that every input is covered exactly $\Delta$ times by the sets $J_i$ and
the singletons. Shearer's
inequality~\cite{CGFS1986} gives
$\sum_iH(X|_{J_i})+\sum_{\text{singletons}}H(X_j)\ge\Delta H(X)$. Since the
singletons number $\Delta n-\sum_i|J_i|$ and each has entropy at most one,
$\sum_i(|J_i|-H(X|_{J_i}))\le\Delta(n-H(X))$. Subadditivity gives
$\sum_i(1-H(Y_i))\le n-H(D(X))$. All summands are nonnegative, and adding
the contributions of the nonaffine outputs proves the inequality. For the
consequence, Lemma~\ref{lem:long-image} with $\tau=1$ and
\eqref{eq:ccg} give $\log|D(\bit^n)|\ge\frac12b^2-O(b\log b)$, so
$n-\log|D(\bit^n)|=o(b^2)$.
\end{proof}

\subsection{Regular input coverage and a biased rule}

A symmetric ternary rule is a word $f=f_0f_1f_2f_3\in\bit^4$, where $f_j$ is
its value on inputs of Hamming weight $j$. For a finite simple undirected cubic graph $G$ let
$F_{f,G}:\bit^{V(G)}\to\bit^{V(G)}$ be defined by
$(F_{f,G}(x))_v=f_{\sigma_v(x)}$, with
$\sigma_v(x)=\sum_{u\in N_G(v)}x_u\in\{0,1,2,3\}$. In particular,
$F_G=F_{0100,G}$ uses the Exactly-One rule $\E$. Let
$c(f)$ be the number of $j\in\{0,1,2\}$ with $f_j\ne f_{j+1}$, and let
$n_f(m)$ be the least order of a simple connected cubic graph $G$ such
that $(\bit^{V(G)},F_{f,G})$ is $m$-universal ($+\infty$ if none exists).
So $n_\E=n_{0100}$. The dual rule $f^*_j=1-f_{3-j}$ satisfies
$\overline{F_{f,G}(\bar x)}=F_{f^*,G}(x)$, where the bar denotes bitwise
complement, hence $n_{f^*}=n_f$. The companion
manuscript~\cite{CDM-classification} shows that exact universality
holds precisely for $c(f)\ge2$, that the six rules with $c(f)=2$
have $n_f(m)=\Theta(b^2)$, and that the two parity rules with
$c(f)=3$ require superpolylogarithmic space. These results are not
used here. For $f=0100$ and its dual, Theorem~\ref{th:explicit-upper}
gives $n_f(m)=\Theta(b^2)$ directly. We prove below, for every rule
$f$ and with the convention $n_f(m)=+\infty$ when no universal host
exists, that all six rules with $c(f)=2$ incur a strict increase in
the leading constant.

For the remainder of this section take $F=F_{f,G}$ on a cubic graph
of order $n$. We first give a bound using only the three inputs
of each output.

\begin{proposition}[Three-variable bound]\label{prop:three}
For $a>0$ let $Z_f(a)=\sum_{i=0}^3\binom3ia^{3f_i-i}$. Then
\[
  \frac{H_*}n\le\frac13\log Z_f(a)+\frac{|\log a|}\tau .
\]
\end{proposition}

\begin{proof}
Fix $0\le t<\tau$. For $s\in V(G)$ let $Y_s=X_t|_{N(s)}\in\bit^{N(s)}$ and apply Gibbs'
inequality with $W(y)=a^{3f_{\wt(y)}-\wt(y)}$, whose total is $Z_f(a)$.
Since $f_{\wt(Y_s)}=X_{t+1}(s)$,
\[
  H(Y_s)\le\log Z_f(a)-\bigl(3\,\mathbb E X_{t+1}(s)-
  \mathbb E\wt(Y_s)\bigr)\log a .
\]
Every vertex lies in exactly three neighbourhoods, so
$\sum_s\wt(Y_s)=3\wt(X_t)$, and Shearer's inequality with $\kappa=3$ and
\eqref{eq:constant-entropy} give
\[
  3H_*\le n\log Z_f(a)-3\log a\,\mathbb E\bigl[\wt(X_{t+1})-\wt(X_t)\bigr].
\]
Summing over $0\le t<\tau$ telescopes the last term, which is at most
$3n|\log a|$ in absolute value.
\end{proof}

\begin{theorem}[Regular biased interaction]\label{th:price}
For every symmetric ternary rule $f$ and every $a>0$ with
$\log Z_f(a)>0$,
\[
  \liminf_{m\to\infty}\frac{n_f(m)}{b^2}\ \ge\ \frac{3}{2\log Z_f(a)} .
\]
In particular, each of the following six rules has a strictly larger
leading lower bound than the unrestricted constant $\frac12$.
The parameter is for the first rule in each row. Use $1/a$ for its dual.
\begin{center}\normalfont
\begin{tabular}{@{}lll@{}}
\toprule
Rule and dual & Choice of $a$ & Lower bound\\
\midrule
$0100,\ 1101$ & positive root of $2a^5-2a-1=0$ & $0.504262\ldots$\\
$0010,\ 1011$ & $\sqrt{(1+\sqrt5)/2}$ & $0.510652\ldots$\\
$0110,\ 1001$ & $79/100$ & $0.524097\ldots$\\
\bottomrule
\end{tabular}
\end{center}
\end{theorem}

\begin{proof}
Fix $\tau\ge1$ and take $m>\tau$. If a host exists, take one of minimum
order $n=n_f(m)$. Lemma~\ref{lem:long-image}, \eqref{eq:ccg} and
Proposition~\ref{prop:three} give
\[
  \frac{n_f(m)}{b^2}\ \ge\
  \frac{\log u(\lfloor m/(\tau+1)\rfloor)/b^2}
       {\frac13\log Z_f(a)+|\log a|/\tau}.
\]
This holds trivially if $n_f(m)=+\infty$. By~\eqref{eq:ccg}
the numerator is at least $\frac12-o(1)$ for fixed $\tau$. Take the lower limit in $m$ and then let
$\tau\to\infty$.

For the three representatives we obtain
\[
\begin{aligned}
 Z_{0100}(a)&=1+3a^2+3a^{-2}+a^{-3},\\
 Z_{0010}(a)&=1+3a+3a^{-1}+a^{-3},\\
 Z_{0110}(a)&=1+3a^2+3a+a^{-3}.
\end{aligned}
\]
Differentiation gives the minimizing choices in the first two rows.
For the third row the minimizer solves $2a^5+a^4-1=0$.
The rational choice $79/100$ suffices for the stated bound.
Changing $i$ to $3-i$ gives $Z_{f^*}(a)=Z_f(1/a)$.
\end{proof}

\begin{remark}[Regularity and bias]\label{rem:regular}
Fix $r\ge1$. Suppose each output applies the same function $\phi:\bit^r\to\bit$
to $r$ distinct inputs, and every bit is read exactly $r$ times.
The proof of Proposition~\ref{prop:three} works with $r$ in place
of three and $Z(a)=\sum_{x\in\bit^r} a^{r\phi(x)-\wt(x)}$. For uniform $X\in\bit^r$,
\[
 Z(1)=2^r,\qquad
 Z'(1)=r2^r\bigl(\Pr(\phi(X)=1)-\tfrac12\bigr).
\]
If $\phi$ is unbalanced, we can choose $a$ close to one with
$1<Z(a)<2^r$. The lower bound $r/(2\log Z(a))$ then exceeds
$\frac12$. This argument uses regular input coverage and the bias of
the common function. It requires no symmetry of the dependency graph.
For balanced $\phi$, convexity of $t\mapsto Z(2^t)$ makes $a=1$
a minimizer, so this argument gives no improvement.
\end{remark}

\subsection{A bound using seven positions}\label{ssec:seven}

The previous argument uses only regular input coverage. Undirected
edges give more information. Around a vertex $s$, the three outputs
at its neighbours all read $s$. We keep track of the other inputs
they share and allow for every possible overlap.

\begin{theorem}[Sharper constants]\label{th:seven}
Let $C_{0100}=9437/10000$ and $C_{0010}=8148/10000$. For
$f\in\{0100,0010\}$ set $C_{f^*}=C_f$. For these four rules,
\[
  \liminf_{m\to\infty}\frac{n_f(m)}{b^2}\ \ge\
  \frac1{2\bigl(1+\frac17\log C_f\bigr)},
\]
that is, at least $0.50604359\ldots$ for Exactly-One and at least
$0.52203604\ldots$ for Exactly-Two.
\end{theorem}

\begin{proof}
By duality we need only consider $0100$ and $0010$.
Use $G,F,X_t,H_*$ as in Proposition~\ref{prop:three}.
Set $w_0=1$ and take
\[
  (w_1,w_2,w_3,z)=
  \begin{cases}
     (124,128,135,96)/100 &\text{for }0100,\\
     (163,262,250,101)/100 &\text{for }0010.
  \end{cases}
\]
For a vertex $s$ with
$N(s)=\{v_1,v_2,v_3\}$ let $\pi_i=N(v_i)\setminus\{s\}$ and
$R_s=\{s\}\cup\pi_1\cup\pi_2\cup\pi_3$. For $X\in\bit^{V(G)}$ write
$r_i=\sigma_{v_i}(X)$ and $h=\sum_if_{r_i}=\sigma_s(F(X))$, and define
\[
  W_s(X)=\frac{w_h^3}{w_{r_1}w_{r_2}w_{r_3}}\,z^{\,r_1+r_2+r_3-9X_s},
  \qquad B(X)=\sum_{v}\log w_{\sigma_v(X)} .
\]
$W_s(X)$ depends only on $X|_{R_s}$. Every vertex is a neighbour of exactly
three vertices and $\sum_v\sigma_v(X)=3\wt(X)$, so
\begin{equation}\label{eq:telescoping}
  \sum_s\log W_s(X)=3\bigl(B(F(X))-B(X)\bigr).
\end{equation}

\emph{The local average.}
Let $\overline W_s=2^{-|R_s|}\sum_{\xi\in\bit^{R_s}}W_s(\xi)$.
The pairs $\pi_i$ form a loopless multigraph with three edges on
their union. A triple edge gives one type, a double edge gives two,
and three distinct edges give five (a triangle, a star, a path,
a two-edge path and a disjoint edge, or a matching).

To compute all eight averages, it suffices to use
polynomials of degree at most three. Fix $X_s=c$ and form the symmetric
matrix $A$ with entries
\[
        A_{ij}=\frac{z^{i+j-2c}}{w_{c+i+j}}\,t^{f_{c+i+j}},
        \qquad i,j\in\bit .
\]
For an edge $uv$ use the entry $A_{X_u X_v}$. Let $P_c(t)$ be the sum
of the three-edge products over all assignments to the $d=|R_s|-1$
distinct endpoints. The exponent of $t$ in each product is $h$, so
\begin{equation}\label{eq:local-average}
  \overline W_s=2^{-d-1}
       \sum_{c=0}^1\sum_{h=0}^3 w_h^3 [t^h]P_c(t).
\end{equation}
Write $p_i=\sum_j A_{ij}$, $q_i=\sum_j A_{ij}^2$, and $S=p_0+p_1$.
We can sum first over the leaves of each pattern.
For example, on $ab,bc,cd$ the two outer sums give $p_i$ and $p_j$
when the middle bits are $i,j$. Table~\ref{tab:overlaps} gives
the resulting polynomials and the rounded values from
\eqref{eq:local-average}.

\begin{table}[!htbp]
\caption{The eight overlap patterns. The last two columns give
$\lceil10^4\,\overline W_s\rceil$ for Exactly-One and Exactly-Two.}
\label{tab:overlaps}
\Description{Each row specifies a multigraph with three edges, its
number of endpoints, the polynomial for that pattern and two rounded
averages. The largest entry of each numerical column occurs for
three disjoint edges.}
\centering
\begin{tabular}{@{}lclrr@{}}
\toprule
Edges & $d$ & $P_c(t)$ & $0100$ & $0010$\\
\midrule
$ab,ab,ab$ & 2 & $\sum_{i,j}A_{ij}^3$          &8487&5458\\
$ab,ab,ac$ & 3 & $\sum_i p_i q_i$              &9089&6958\\
$ab,ab,cd$ & 4 & $S\sum_i q_i$                 &9063&7724\\
$ab,ac,bc$ & 3 & $\operatorname{tr}(A^3)$       &9189&8134\\
$ab,ac,ad$ & 4 & $\sum_i p_i^3$                &9390&7708\\
$ab,bc,cd$ & 4 & $\sum_{i,j}p_i A_{ij}p_j$     &9434&7619\\
$ab,bc,de$ & 5 & $S\sum_i p_i^2$               &9421&8002\\
$ab,cd,ef$ & 6 & $S^3$                         &9437&8148\\
\bottomrule
\end{tabular}
\end{table}

The maximum in each column is attained on three disjoint edges.
Since the weights $w_h$ and $z$ are rational, each $\overline W_s$
is a rational number. The entries of Table~\ref{tab:overlaps} were
computed in exact rational arithmetic, both
from~\eqref{eq:local-average} and directly from the definition of
$\overline W_s$, and rounded up. It follows that
$\overline W_s\le C_f$ for every $s$.

\emph{Entropy bound.}
A vertex $v$ lies in $R_s$ only if $s=v$ or $s$ is the endpoint of a
non-backtracking walk $v,u,s$. Thus $v$ lies in at most $1+3\cdot2=7$ sets $R_s$.
Add $7-|\{s:v\in R_s\}|$ copies of $\{v\}$ for each $v$. There are
$7n-\sum_s|R_s|$ singletons, each of entropy at most one. Shearer's
inequality with $\kappa=7$, Gibbs' inequality for $X_t|_{R_s}$ with weight
$W_s$, and~\eqref{eq:telescoping} give
\[
 \begin{aligned}
  7H_* &\le\sum_s\Bigl(|R_s|+\log\overline W_s-
                    \mathbb E\log W_s(X_t)\Bigr)+7n-\sum_s|R_s|\\
       &\le 7n+n\log C_f-3\,\mathbb E\bigl[B(X_{t+1})-B(X_t)\bigr].
 \end{aligned}
\]
Sum over $0\le t<\tau$. The potential terms telescope, and
$|B(X)|\le n\max_i|\log w_i|$ gives
\[
  \frac{H_*}{n}\le1+\frac{\log C_f}{7}
                      +\frac{6\max_i|\log w_i|}{7\tau}.
\]
Apply Lemma~\ref{lem:long-image} and take the limits in the same order
as in Theorem~\ref{th:price}. Duality gives the remaining cases.
\end{proof}

\begin{proof}[Conclusion of the proof of Theorem~\ref{th:main}]
Theorem~\ref{th:explicit-upper} supplies the graph and the upper
limit, since $g(b)=o(b)$. Theorem~\ref{th:seven} with $f=0100$
gives the lower limit. The strict comparison with $0.506$ is
equivalent to $2^{21}(9437/10000)^{253}<1$.
\end{proof}

\begin{corollary}[Successor labels with a cubic decoder]\label{cor:local-decoder}
All systems of order at most $m$ admit successor labels with a common
connected cubic Exactly-One decoder on $(20/3+o(1))b^2$ bits.
The labels are computable in $O(m\,\mathrm{polylog}\,m)$ bit
operations. Every such decoder needs at least $0.506\,b^2$ bits for
all sufficiently large $m$.
\end{corollary}
\begin{proof}
Use the images under $\varphi_T$ as labels. Conversely the decoder
of any such scheme is an $m$-universal host, so the claims follow
from Theorems~\ref{th:main} and~\ref{th:algorithm}.
\end{proof}

\section{Target-dependent hosts and Boolean circuits}\label{sec:algorithms}
What if the network can be chosen after the target is known?
A counting argument still applies, since the total number of states
over the family of small hosts is constrained by
Proposition~\ref{prop:state-count}.

\subsection{Choosing the graph for the target}

\begin{theorem}[Target-dependent hosts]\label{th:individual}
Let $h_{\E}(m)$ be the maximum, over systems $(X,T)$ with $|X|=m$,
of the minimum order of a simple connected cubic Exactly-One graph
admitting an exact embedding of that system. Then, as $m\to\infty$,
\[
 h_{\E}(m)=\Omega\left(\frac{b^2}{\log b}\right),
 \qquad h_{\E}(m)=O(b^2).
\]
\end{theorem}

\begin{proof}
The upper bound follows from Theorem~\ref{th:main}. Put $n=h_\E(m)$.
A labeled cubic graph of order $j$ can be specified by listing
three neighbours per vertex, giving at most $j^{3j}$ possibilities.
All such graphs of order at most $n$ therefore have at most
$2^{n+O(n\log(n+1))}$ configurations in total. By
Proposition~\ref{prop:state-count} and \eqref{eq:ccg},
$n\log(n+1)=\Omega(b^2)$. The upper bound gives $\log(n+1)=O(\log b)$,
which proves the claim. Allowing a different symmetric ternary rule
for each graph multiplies the count by at most sixteen and leaves
the lower bound unchanged.
\end{proof}

\subsection{Dynamical circuit complexity}\label{ssec:circuits}

A Boolean circuit $C$ with $n$ inputs and $n$ outputs over the basis of
all Boolean functions of two arguments computes a map
$U_C:\bit^n\to\bit^n$. Outputs may be input wires. Its size $|C|$ is $n$
plus the number of gates. Fan-out is unrestricted. For a system $(X,T)$ let
\[
  \mathrm{dc}(T)=\min\{|C|:(X,T)\text{ has an exact embedding into }
  (\bit^n,U_C)\},\qquad
  \mathrm{dc}(m)=\max_{|X|=m}\mathrm{dc}(T).
\]

\begin{theorem}[Dynamical circuit complexity]\label{th:dc}
\begin{enumerate}
\item $\mathrm{dc}(m)=\Omega(b^2/\log b)$.
\item For every $m\ge2$ a single circuit $C_m$ of depth one and size
      $\frac12b^2+O(b\,g(b))$ embeds every system of order at most $m$.
\item Let
      $\mathrm{bin}:\{0,\ldots,m-1\}\to\bit^k$ be the binary
      representation on exactly $k$ bits, padded with leading zeros when
      necessary. For an absolute constant $c'>0$, some map $T$ on
      $\{0,\ldots,m-1\}$ is such that every circuit $C$ with $k$ inputs and
      outputs satisfying $U_C(\mathrm{bin}(x))=\mathrm{bin}(T(x))$ for all
      $x$ has size at least $c'm$.
\end{enumerate}
\end{theorem}

\begin{proof}
(1) A circuit of size $N'\ge n$ with $n$ inputs is determined by $n$, by the
function and the two predecessors of each gate in a topological
ordering, and by the node feeding each output. Hence there are at most $2^{cN\log
N}$ circuits of size at
most $N\ge2$, for an absolute constant $c$, each with at most $2^N$ states.
If all systems of order $m$ embed into circuits of size at most $N$,
Proposition~\ref{prop:state-count} and~\eqref{eq:ccg} give
$N+cN\log N\ge\frac12b^2-O(b\log b)$. If $N\ge b^2$ we are done. Otherwise
$\log N\le2\log b$ and $N=\Omega(b^2/\log b)$.

(2) Use the decoder constructed in Theorem~\ref{th:binary}.
Its copies are wires, and
the $O(b\,g(b))$ other outputs are single gates.

(3) With the encoding fixed, a circuit realizes at most one map $T$,
and there are $m^m$ maps. If all had
circuits of size at most $N$, the count in (1) would give
$cN\log N\ge m\log m$ for $N\ge2$. If $N<m$ this implies $N>m/c$.
Decreasing the absolute constant covers the remaining small values of $m$.
\end{proof}

For the prescribed binary encoding the worst-case size is at least
linear in $m$. With a target-dependent encoding, a single depth-one
circuit suffices for all targets. Its size excludes the description
of the encoding. For circuits that may themselves depend on the target,
the bounds on $\mathrm{dc}(m)$ still differ by a factor $O(\log b)$.

\section{Conclusions}\label{sec:conclusions}

The transition from one input to two changes the space cost of
exact universality from $\Theta(m^2/\ln m)$ to $\Theta(b^2)$.
At locality two the unrestricted leading coefficient is attainable.
A common unbalanced rule with regular input coverage incurs a strict
penalty. For Exactly-One on connected cubic graphs, the weighted path
code and the physical countdown yield the same order of growth as
in the unrestricted model, with the bounds
\[
 \frac{1}{2\bigl(1+\tfrac17\log(9437/10000)\bigr)}
 \le \liminf_{m\to\infty}\frac{n_\E(m)}{b^2}
 \le \limsup_{m\to\infty}\frac{n_\E(m)}{b^2}
 \le \frac{20}{3}.
\]
Does this ratio converge, and what is its optimal leading coefficient?
The largest cost in the construction comes from transmitting bits
along undirected lines while preventing signals from travelling
backwards. A more economical line or a different realization of
long transients could narrow the gap. On the lower-bound side,
larger neighbourhoods may expose additional restrictions on
iterated images.

Two further questions concern the role of the encoding. Can a
locality-two decoder also attain the second term $-b\log b$ of
the unrestricted optimum? How much does a target-dependent choice
of graph or circuit save in the worst case? For both models the
current bounds leave a factor of order $\log b$.
The complexity of describing or computing a succinct encoding is
a separate question from the number of bits in a single encoded state.

\begin{acks}
ChatGPT (OpenAI) was used to assist in exploring proof
strategies, refining and checking mathematical arguments,
implementing supplementary checks, and preparing and
revising the manuscript.
The authors take full responsibility for the correctness
and integrity of the work.
\end{acks}

\bibliographystyle{ACM-Reference-Format}
\bibliography{bib}

%

\end{document}